\documentclass[twocolumn]{aastex701}
\usepackage{amsmath,amssymb}

\begin{document}
\title{Massive Star Cluster Formation Triggered by Gas Collisions in Low-Metallicity, Strong FUV Environments}

\author{Ryunosuke Maeda}
\email{maeda.ryunosuke1995@gmail.com}
\affiliation{Department of Physics and Astronomy, Seoul National University, Seoul 08826, Republic of Korea}
\affiliation{Research Institute of Basic Sciences (RIBS), Seoul National University, Seoul 08826, Republic of Korea}
\affiliation{Astronomical Institute, Tohoku University, 6-3 Aramaki, Aoba, Sendai 980-8578, Japan}
\author{Kazuyuki Omukai}
\email{your.email@example.com}
\affiliation{Astronomical Institute, Tohoku University, 6-3 Aramaki, Aoba, Sendai 980-8578, Japan}
\author{Tsuyoshi Inoue}
\email{your.email@example.com}
\affiliation{Department of Physics, Konan University, Okamoto 8-9-1, Higashi-Nada, Kobe 658-8501, Japan}
\author{Woong-Tae Kim}
\email{your.email@example.com}
\affiliation{Department of Physics and Astronomy, Seoul National University, Seoul 08826, Republic of Korea}
\affiliation{SNU Astronomy Research Center, Seoul National University, Seoul 08826, Republic of Korea}

\begin{abstract}
Recent JWST observations have begun to reveal young massive cluster (YMC) formation sites in the early Universe, yet their formation mechanisms remain poorly understood. We use three-dimensional magnetohydrodynamic simulations to 
investigate how metallicity and the far-ultraviolet (FUV) radiation field affect our previously proposed YMC formation scenario triggered by fast \ion{H}{1} gas collisions. 
We find that small clumps generated through thermal instability in the post-shock layer grow into larger cluster-forming clouds through gravitational accumulation. 
This evolutionary sequence remains largely unchanged across the parameter range explored.
When radiative cooling is sufficiently efficient, the characteristic cluster mass is primarily regulated by magnetic-field amplification until the magnetic pressure becomes comparable to the upstream ram pressure, whereas metallicity and the FUV radiation field play only secondary roles. 
This finding is broadly consistent with the observed positive correlation between the ram pressure of colliding gas flows and cluster mass in nearby galaxies. 
Simple analytic arguments further suggest that high-pressure environments favorable for massive cluster formation are more readily achieved in the early Universe through cold accretion and galaxy collisions, consistent with YMCs recently identified by JWST.
\end{abstract}

\section{Introduction}
Recent observations with the James Webb Space Telescope (JWST) have revealed active sites of massive star cluster formation in distant galaxies at redshifts $z\sim4$--12 \citep[e.g.,][]{vanzella2022early,vanzella2023jwst,adamo2024,fujimoto2025,nakane2025,messa2026}, identifying compact stellar systems with masses comparable to present-day globular clusters and metallicities of order a few percent of $Z_\odot$. 
Moreover, a substantial fraction of star formation at these epochs appears to occur within such compact systems, potentially exceeding $30\%$ of the total star formation activity \citep[e.g.,][]{vanzella2022early,vanzella2023jwst}.
These findings together indicate that star formation proceeds in a highly clustered mode, in which compact clumps can dominate the local stellar mass budget, and may collectively account for a significant fraction of early galaxy growth \citep[][]{nakane2025}. 
The prevalence of such clustered star formation across a wide range of redshifts raises the question of whether these systems represent the progenitors of present-day globular clusters, and how their formation is shaped by the extreme physical conditions of early galaxies. 
Understanding star cluster formation in these environments is therefore crucial for linking star formation across cosmic time to the origin of globular clusters and broader galaxy evolution. 

On the theoretical side, the formation of individual massive star clusters has often been investigated using high-resolution numerical simulations of the gravitational collapse of isolated spherical molecular clouds, which resolve the internal structure and follow the star formation process in detail \citep[e.g.,][]{dale2012II,kim2018modeling,fukushima2020star,fukushima2022far,fujii2022sirius,Guszejnov2022,Grudic2018}. These studies indicate that massive star cluster formation requires molecular clouds to be sufficiently massive and compact, with typical masses $M \gtrsim 10^5~\mathrm{M_\odot}$ and surface densities $\Sigma \gtrsim 400~\mathrm{M_\odot~pc^{-2}}$ \citep[e.g.,][]{fukushima2022far}. Such high-surface-density clouds provide favorable conditions for massive cluster formation, as stellar feedback becomes less effective and allows high star formation efficiency. However, such extreme initial conditions are rarely observed in the local Universe \citep[e.g.,][]{longmore2014formation}. In contrast, recent ALMA observations show that gas surface densities as high as $\Sigma \sim 10^{3}-10^{5}~\mathrm{M_\odot~pc^{-2}}$ can be reached in high-redshift galaxies \citep[][]{fujimoto2025}, although the physical processes responsible for assembling such compact gas structures remain unclear. 
One possible pathway to forming such dense clouds is radiative regulation in metal-poor environments. 
Radiation-hydrodynamic simulations have shown that, under strong far-ultraviolet (FUV) irradiation, star formation can be delayed while the cloud continues to contract due to differences in the heating and cooling rates, eventually reaching high densities where compact clusters form \citep{chon2025}.
However, this scenario does not include dynamical compression by large-scale gas flows, which may be essential for establishing such high-density conditions in realistic galactic environments.

Such dynamical compression naturally arises from large-scale gas motions, including cloud-cloud or galaxy-driven collisions.
Gas collisions are a promising mechanism for forming the dense gas structures required for young massive cluster (YMC) formation. In support of this scenario, recent observations of the Large Magellanic Cloud (LMC) show that YMCs are preferentially located in regions where gas collisions occur as a result of interactions with the Small Magellanic Cloud (SMC) \citep{fukui2017formation,tsuge2019formation}.
The observed collision velocities ($\sim100~\mathrm{km\,s^{-1}}$) and spatial scales ($\sim$kpc) exceed those of typical interstellar shocks, suggesting that such fast collisions may play a key role in the YMC formation.
This formation scenario is consistent with previous studies showing that interacting galaxies host enhanced populations of YMCs \citep{ashman1992formation}.
\citet{tsuge2021formation2} further found a positive correlation between the YMC mass and the ram pressure of gas collisions among YMC-forming regions in the LMC, the Milky Way, and the Antennae galaxies.
Together, these observations consistently point to large-scale gas collisions as a key driver of dense cluster formation, motivating theoretical studies of collision-driven cluster formation across a wide range of physical conditions.

Previous studies of collision-driven structure formation have explored both cluster formation and low-metallicity gas dynamics, but with different physical ingredients and levels of complexity, often omitting key physical processes such as self-gravity and stellar feedback, as reviewed below.
Our previous three-dimensional (3D) magnetohydrodynamic (MHD) simulations showed that fast gas collisions can induce the formation of massive clumps with properties suitable for YMC progenitors, and that such clumps can remain bound even in the presence of \ion{H}{2}-region feedback \citep{maeda2021formation,maeda2024impact}. However, these studies were limited to near-solar metallicity conditions.
In contrast, simulations of gas collisions in low-metallicity environments have mainly focused on interstellar cloud formation rather than star cluster formation. For example, \citet{Inoue2015} investigated the metallicity dependence of thermal instability, while \citet{kobayashi2023metallicity} examined molecular cloud properties using self-gravitating MHD simulations over a range of subsolar metallicities.

To address this gap, we perform a suite of self-gravitating MHD simulations of \ion{H}{1} gas collisions over a wide range of gas metallicities and ambient ultraviolet radiation field strengths, including feedback from massive stars. We use these simulations to investigate how these environmental factors regulate collision-driven cluster formation, and thereby clarify the key physical differences between star formation in present-day galaxies and in the early Universe.

This paper is organized as follows.
In Section~2, we describe the numerical methods and simulation setups.
The results of the simulations and their analysis are presented in Section~3.
Finally, Section~4 discusses the implications of our results and summarizes the main conclusions of this study.

\section{Method} \label{sec:method}
We simulate gas collisions in a local cubic computational domain with a side length $L_{\mathrm{box}} = 100~\mathrm{pc}$, resolved by $512^3$ uniform grid cells, corresponding to a spatial resolution of $\sim 0.2~\mathrm{pc}$. This resolution is sufficient to capture the characteristic scales of young massive clusters (YMCs; $\lesssim 10~\mathrm{pc}$).

We perform three-dimensional ideal MHD simulations in an Eulerian framework, incorporating non-equilibrium chemistry, radiative cooling and heating, self-gravity, and stellar feedback from \ion{H}{2} regions. 
The governing equations and most numerical methods are described in our previous studies \citep{maeda2021formation,maeda2024impact}, where we used a numerical code largely based on the implementations developed by \citet{inoue2008two,inoue2009two,inoue2012formation}, \citet{Inoue2015}, and \citet{Inoue2016}.
Compared to our previous studies \citep{maeda2021formation,maeda2024impact}, we here include additional cooling processes relevant to low-metallicity environments.
In this section, we briefly summarize the basic equations that we solve, the numerical methods that we adopt, and describe the simulation setup used to investigate star cluster formation in low-metallicity environments.

\subsection{Basic equations}
We model the evolution of the interstellar medium by solving the coupled system of ideal MHD equations, non-equilibrium chemistry, self-gravity, and stellar feedback. The total gas density $\rho$ is computed by summing the mass densities of all chemical species,
\begin{equation}
\rho = \sum_{\alpha} m_{\alpha} n_{\alpha},
\end{equation}
where $m_{\alpha}$ and $n_{\alpha}$ denote the mass and number density of species $\alpha$, respectively. The index $\alpha$ runs over $\mathrm{p}$, $\mathrm{e}$, $\mathrm{H}$, $\mathrm{H}_{2}$, $\mathrm{H^-}$, $\mathrm{He}$, $\mathrm{He}^{+}$, $\mathrm{C}$, $\mathrm{C}^{+}$, $\mathrm{CO}$, and $\mathrm{O}$.
The set of governing equations adopted in this study is
\begin{equation}\label{eq:con}
\frac{\partial n_{\alpha}}{\partial t}+\nabla \cdot(n_{\alpha} \boldsymbol{v})=f_{\mathrm{\alpha}}\left(n_{\mathrm{\beta}}, N_{\mathrm{\beta}}, T, G_\mathrm{UV} \right)-\dot{n}_\mathrm{\alpha, SF},
\end{equation}
\begin{align}
  \begin{split}
    \frac{\partial}{\partial t} \left(\rho \boldsymbol{v} \right)+\nabla \cdot  &\left( \rho \boldsymbol{v} \otimes \boldsymbol{v} + P -\frac{1}{4 \pi} \boldsymbol{B} \otimes \boldsymbol{B} \right. \\
    & \left. +\frac{1}{8 \pi} B^2 \right)=-\rho \nabla \Phi,
  \end{split}
\end{align}
\begin{align}
  \begin{split}
    \frac{\partial}{\partial t} (\frac{1}{2} \rho v^{2} &+\rho \epsilon+\frac{B^{2}}{8 \pi})+\nabla \cdot \left[\rho \boldsymbol{v}\left(\frac{1}{2} v^{2}+h\right) \right. \\
    & \left.+\frac{1}{4 \pi}(\boldsymbol{B} \times \boldsymbol{v}) \times \boldsymbol{B}\right]=-\rho \mathcal{L}\left(n_{\mathrm{\beta}}, N_{\mathrm{\beta}}, T, G_\mathrm{UV}\right)+S_\mathrm{MS},
  \end{split}
  \label{eq:engy-feed}
 \end{align}
\begin{equation}
\epsilon=\frac{1}{\gamma-1} \frac{P}{\rho}\ , \ h=\frac{\gamma}{\gamma-1} \frac{P}{\rho},
\end{equation}
\begin{equation}
\frac{\partial \boldsymbol{B}}{\partial t}+\mathbf{\nabla} \times(\boldsymbol{B} \times \boldsymbol{v})=0,
\end{equation}
\begin{equation}
\nabla \cdot \boldsymbol{B}=0,
\end{equation}
\begin{equation}
\nabla^{2} \Phi=4 \pi G \rho + 4 \pi G \rho_\mathrm{SC},
\end{equation}
where $P$, $T$, $\boldsymbol{v}$, $\boldsymbol{B}$, and $\Phi$ denote the gas pressure, temperature, velocity, magnetic field, and gravitational potential, respectively.
The quantities $\epsilon$ and $h$ represent the specific internal energy and specific enthalpy, $\gamma$ is the ratio of specific heats, and $G$ is the gravitational constant.
In Equations~(2)--(8), $N_{\beta}$, $f_{\alpha}$, and $\mathcal{L}$ correspond to the column density of species $\beta$, the chemical reaction rates, and the net volumetric cooling rate, respectively.
The parameter $G_{\mathrm{UV}}$ specifies the strength of the background UV radiation field, while $\dot{n}_\mathrm{\alpha, SF}$ denotes the depletion rate of species $\alpha$ due to star formation. 

To follow the formation of molecular gas from an initially atomic \ion{H}{1} medium, we include a non-equilibrium chemical network coupled with radiative cooling and heating processes.
The adopted chemical reactions and thermal processes are summarized in Tables~1 and~2 of \citet{Inoue2015}.
Cooling at high temperatures is computed using collisional ionization equilibrium (CIE) cooling tables derived with Cloudy (v10.00; \citealt{Gnat2012}). To ensure a smooth transition between the non-equilibrium cooling and the CIE regime, we switch to the CIE cooling function over the temperature range $2 \times 10^{4}~\mathrm{K} < T < 3.5 \times 10^{4}~\mathrm{K}$, following the approach of \citet{Kim2023}.
UV shielding is treated using an approximate radiative transfer scheme based on a two-ray approximation from the computational boundaries.
Within this framework, only the external UV radiation field is considered, while local UV radiation from massive stars is not included in the chemical rate calculations.

We adopt a stochastic star formation model using the star formation efficiency (SFE) and photoionization feedback implemented as heating within \ion{H}{2} regions, following \citet{maeda2024impact}.
We first identify star-forming candidate cells and then stochastically select star-forming cells according to the adopted SFE per free-fall time \citep[e.g.,][]{krumholz2011universal}.
Star-forming candidate cells are defined as those satisfying all of the following criteria adopted in previous studies: high gas density ($n_\mathrm{hd} = 2.56 \times 10^{4}\mathrm{cm^{-3}}$), gravitational boundedness ($E_{\mathrm{th}} + E_{\mathrm{kin}} + E_{\mathrm{mag}} + E_{\mathrm{grav}} < 0$), and a local minimum in the gravitational potential \citep{fukushima2020star,hirai2021sirius}.
Half of the gas mass in the selected cells is converted into star cluster particles whose initial positions and velocities are inherited from their parent gas cells.

Star cluster particles hosting massive stars drive stellar photoionization feedback.
The stellar population within each star cluster particle is sampled from a Kroupa initial mass function with an upper stellar-mass cutoff of $150~\mathrm{M_{\odot}}$ \citep{kroupa2001variation,fujii2022sirius}. 
For cluster particles containing massive stars, the total ionizing photon production rate is computed by summing the contributions from all massive stars within each cluster particle, adopting stellar-mass–dependent fitting formulae for the ionizing photon rate from \citet{fujii2022sirius}.
We then estimate the corresponding Strömgren radius and heat the gas within this radius to $10^{4}~\mathrm{K}$, characteristic of \ion{H}{2} regions.
This photoionization heating is included in the energy equation as a source term, $S_{\mathrm{MS}}$.
Note that we do not include supernova feedback in these calculations, as the formation timescale of massive star clusters is expected to be shorter than the typical onset time of supernova explosions ($\sim 8\,\mathrm{Myr}$ for a $20~M_\odot$ star).

The dynamical evolution of star cluster particles is followed by integrating their equations of motion. 
We include both the self-gravitational potential of the gas and a simplified stellar gravitational potential following \citet{maeda2024impact}.

The full set of equations is solved using an operator-splitting approach.
The MHD equations are evolved in conservative form with a second-order Godunov-type finite-volume scheme \citep{van1997flux}, following the implementation of \citet{sano1999higher}.
The induction equation is treated using the constrained transport technique combined with the method of characteristics \citep{clarke1996consistent}.
Radiative cooling and heating are integrated with a second-order explicit scheme, while chemical reactions are solved using the piecewise exact solution method \citep{inoue2008two}.
Self-gravity is calculated by solving the Poisson equation with the telegraph equation method \citep{maeda2024improved}.
The orbits of star cluster particles are integrated using a fourth-order Runge--Kutta scheme \citep[e.g.,][]{press1986numerical}.
The star formation and stellar feedback prescriptions summarized above follow those described in \citet{maeda2024impact}.

\subsection{Simulation setup}
We briefly summarize the fiducial simulation setup adopted in \citet{maeda2021formation} and \citet{maeda2024impact}, with modifications tailored to conditions relevant to the early Universe. 

The colliding flows are aligned with the $x$-axis.
Periodic boundary conditions are adopted in the $y$ and $z$-directions for both the gas and gravitational potential. 
Along the x-direction, continuous inflow conditions are applied to the gas, while the gravitational potential at the boundaries is evaluated following the method of \citet{miyama1987fragmentation}.

The adopted inflow velocity ($v_0=20~\mathrm{km\ s^{-1}}$) is comparable to the virial velocity of atomic-cooling halos ($M_{\rm halo}\sim10^{8}~M_\odot$) at $z\sim10$, where efficient \ion{H}{1} cooling enables the formation of the first normal galaxies \citep{Barkana2001}. 
The inflow direction is assumed to be along the $x$-direction. 

We adopt a fiducial mean initial density for the \ion{H}{1} of $\langle n_0\rangle \sim 10~\mathrm{cm^{-3}}$, motivated by the analytic estimate of cold gas accretion from the surrounding medium
(see Equation~\ref{eq:nacc} in Section~4.3).
For an atomic-cooling halo with $M_{\rm halo}\sim10^{8}~M_\odot$
at $z\sim10$, the estimated accretion-flow density is of order $\sim10~\mathrm{cm^{-3}}$ for a covering factor of order unity.
We introduce density fluctuations using Kolmogorov's power spectrum, where the density dispersion is set to $20\%$ of the average density $\left\langle n_{0}\right\rangle$. 

A summary of the initial parameters is provided in Table~\ref{tab:models}.

A uniform magnetic field, oriented at $45^{\circ}$ relative to the $x$-axis in the $x$--$y$ plane, is initially set with a strength of $3.0\ \mathrm{\mu G}$, chosen to be consistent with our previous calculations \citep{maeda2021formation}.

The gas metallicity takes values of $Z = 10^{-1}, 10^{-2}$, and $10^{-3}~Z_{\odot}$ to explore low-metallicity environments.
The abundances of carbon and oxygen are assumed to scale linearly with metallicity, $Z/Z_{\odot}$, while the relative abundances among individual species are determined by chemical and thermal equilibrium; the resulting initial abundances adopted in each model are listed in Table~\ref{tab:abundance}.
The background FUV radiation field is set to either the Habing field, $G_{0}$, or an enhanced field of $100~G_{0}$ to represent starburst conditions. 
The detailed model parameters are summarized in Table~\ref{tab:models}.

\begin{figure}[!t]
\centerline{
\includegraphics[clip, width=0.5\textwidth]{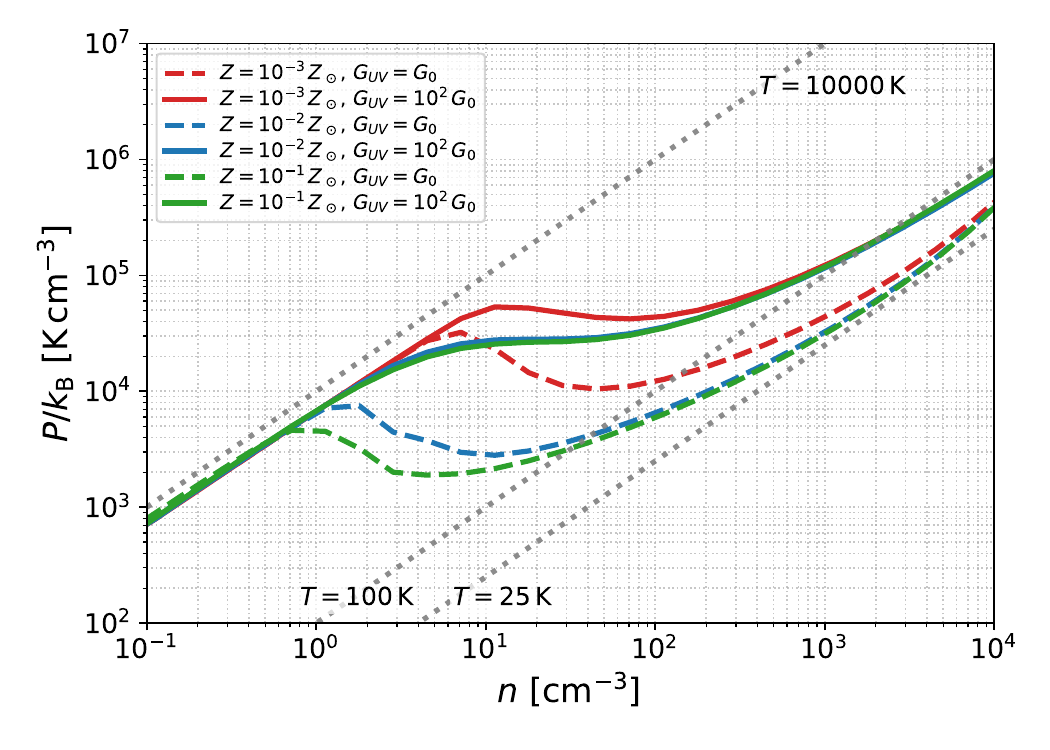}}
\caption{Thermal equilibrium curves in the density--pressure plane. The horizontal axis shows the number density $n$, and the vertical axis shows the pressure normalized by the Boltzmann constant, $P/k_{\rm B}$. Colors indicate metallicity, with green, blue, and red corresponding to $Z=10^{-1}Z_\odot$, $10^{-2}Z_\odot$, and $10^{-3}Z_\odot$, respectively. Line styles represent the UV intensity, where solid and dashed lines denote $G_\mathrm{UV}=10^{2}~G_0$ and $G_0$. The black dotted lines indicate isothermal lines at $T=25\,\mathrm{K}$, $10^{2}\,\mathrm{K}$, and $10^{4}\,\mathrm{K}$. The transition from the warm to cold phase shifts toward higher densities and pressures at lower metallicity and stronger UV radiation.
\label{fig:Theq}}
\end{figure}

The initial thermal pressure and temperature are determined self-consistently from chemical and thermal equilibrium for each model (see Table~\ref{tab:models}). The thermal equilibrium curves for gas with different metallicities and FUV intensities are shown in Figure~\ref{fig:Theq}. The color denotes metallicity, with green, blue, and red corresponding to $Z/Z_\odot=10^{-1}$, $Z/Z_\odot=10^{-2}$, and $Z/Z_\odot=10^{-3}$, respectively, while the line style indicates the FUV radiation field, with solid and dashed lines representing $G_\mathrm{UV}=10^{2}~G_0$ and $G_\mathrm{UV}=G_0$, respectively. In the strong-FUV models, the equilibrium temperature becomes higher owing to enhanced photoelectric heating. 
Furthermore, the local maximum of the thermal equilibrium curve shifts toward higher densities at lower metallicities because this feature is associated with the density at which metal-line cooling becomes efficient \citep[e.g.,][]{Bialy2019}. 

\begin{deluxetable*}{lcccccccc}
\tablenum{1}
\tablecaption{Initial conditions and model parameters of the simulations\label{tab:models}}
\tablewidth{0pt}
\tablehead{
\colhead{Model} &
\colhead{$v_\mathrm{col}$ [$\mathrm{km~s^{-1}}$]} &
\colhead{$\langle n_{0}\rangle$ [$\mathrm{cm^{-3}}$]} &
\colhead{$B_{0}$ [$\mathrm{\mu G}$]} &
\colhead{$Z$ [$\mathrm{Z_\odot}$]} &
\colhead{$G_\mathrm{UV}$ [$G_0$]} &
\colhead{$T_{0}$ [$\mathrm{K}$]} &
\colhead{$\mathcal{M}$} &
\colhead{$t_{\rm SF}$ [$\mathrm{Myr}$]}
}
\startdata
Zm1G1    & $20$ & $10$ & $3.0$ & $10^{-1}$ & $1$   & $1.9\times10^{2}$ & $14.0$ & 10.25 \\
Zm1G100  & $20$ & $10$ & $3.0$ & $10^{-1}$ & $100$ & $2.2\times10^{3}$ & $4.1$  & 13.0  \\
Zm2G1    & $20$ & $10$ & $3.0$ & $10^{-2}$ & $1$   & $2.4\times10^{2}$ & $12.4$ & 11.75  \\
Zm2G100  & $20$ & $10$ & $3.0$ & $10^{-2}$ & $100$ & $2.4\times10^{3}$ & $3.9$  & 16.25 \\
Zm3G1    & $20$ & $10$ & $3.0$ & $10^{-3}$ & $1$   & $1.7\times10^{3}$ & $4.7$  & 15.25 \\
Zm3G100  & $20$ & $10$ & $3.0$ & $10^{-3}$ & $100$ & $4.5\times10^{3}$ & $2.9$  & 23.0  \\
\enddata
\caption{Summary of the simulation parameters. The table lists the collision velocity $v_\mathrm{col}$, initial mean density $\langle n_0 \rangle$, magnetic field strength $B_0$, gas metallicity $Z$, FUV radiation field strength $G_\mathrm{UV}$, initial temperature $T_0$, 
Mach number $\mathcal{M}$,
and 
star formation onset time $t_{\rm SF}$ for each model.
In all runs, $v_\mathrm{col}$, $\langle n_0 \rangle$, and $B_0$ are fixed, while $Z$ and $G_\mathrm{UV}$ are varied to investigate the environmental dependence of the thermal evolution and structure formation.
\label{tab:prm}
}
\end{deluxetable*}

\begin{deluxetable*}{lcccccccccc}
\tablenum{2}
\tablecaption{Initial chemical abundances of the gas
\label{tab:abundance}}
\tablewidth{0pt}
\tablehead{
\colhead{Model} &
\colhead{$x_{\rm H}$} &
\colhead{$x_{\rm p}$} &
\colhead{$x_{\rm H_2}$} &
\colhead{$x_{\rm H^{-}}$} &
\colhead{$x_{\rm He}$} &
\colhead{$x_{\rm He^+}$} &
\colhead{$x_{\rm C}$} &
\colhead{$x_{\rm C^+}$} &
\colhead{$x_{\rm CO}$} &
\colhead{$x_{\rm O}$}
}
\startdata
Zm1G1   & 0.91 & $4.9\times10^{-4}$ & $5.9\times10^{-7}$& $6.5\times10^{-11}$ & 0.090 & $4.4\times10^{-5}$ & $1.0\times10^{-9}$ & $1.4\times10^{-5}$ & $9.2\times10^{-20}$ & $3.2\times10^{-5}$ \\
Zm1G100 & 0.91 & $1.1\times10^{-3}$ & $9.9\times10^{-10}$& $1.2\times10^{-11}$ & 0.090 & $9.5\times10^{-5}$ & $5.1\times10^{-12}$ & $1.4\times10^{-5}$ & $7.3\times10^{-44}$ & $3.2\times10^{-5}$ \\
Zm2G1   & 0.91 & $5.3\times10^{-4}$ & $5.9\times10^{-8}$& 
$8.5\times10^{-11}$ & 0.090 & $4.8\times10^{-5}$ & $9.5\times10^{-11}$ & $1.4\times10^{-6}$ & $9.2\times10^{-23}$ & $3.2\times10^{-6}$ \\
Zm2G100 & 0.91 & $1.2\times10^{-3}$ & $1.1\times10^{-10}$& $1.3\times10^{-11}$ & 0.090 & $9.8\times10^{-5}$ & $5.1\times10^{-13}$ & $1.4\times10^{-6}$ & $7.3\times10^{-46}$ & $3.2\times10^{-6}$ \\
Zm3G1   & 0.91 & $1.0\times10^{-3}$ & $1.7\times10^{-8}$& $8.3\times10^{-10}$ & 0.090 & $8.7\times10^{-5}$ & $5.5\times10^{-12}$ & $1.4\times10^{-7}$ & $2.6\times10^{-25}$ & $3.2\times10^{-7}$ \\
Zm3G100 & 0.91 & $1.5\times10^{-3}$ & $5.0\times10^{-11}$& $2.5\times10^{-11}$ & 0.090 & $1.2\times10^{-4}$ & $4.3\times10^{-14}$ & $1.4\times10^{-7}$ & $3.3\times10^{-46}$ & $3.2\times10^{-7}$ \\
\enddata
\caption{Initial chemical abundances for each model, defined as $x_i \equiv n_i / \sum n_i$. The table lists the fractional abundances of major species, including atomic, ionized, and molecular components. These abundances are used as initial conditions for the chemical network and are determined consistently with the adopted metallicity and FUV radiation field strength in each model.}
\end{deluxetable*}

\section{Results}
We investigate the environmental dependence of YMC formation triggered by rapid gas collisions, focusing on gas metallicity and UV radiation strength.
In Section~\ref{sec:ps}, we describe the early evolution of gas in the shocked layer formed by the collision, and in Section~\ref{sec:clump}, we examine the resulting clump formation within the compressed layer.
In both sections, we first present the results for a fiducial model with metallicity $Z=10^{-2}~\mathrm{Z_\odot}$ and UV radiation field strength $10^{2}~G_\mathrm{0}$, followed by an exploration of how they vary with environmental conditions.

\subsection{Post-shock evolution under different environmental conditions \label{sec:ps}}
\subsubsection{Fiducial Model (Zm2G100)}
\begin{figure*}[!t]
\centerline{
\includegraphics[clip, width=0.9\textwidth]{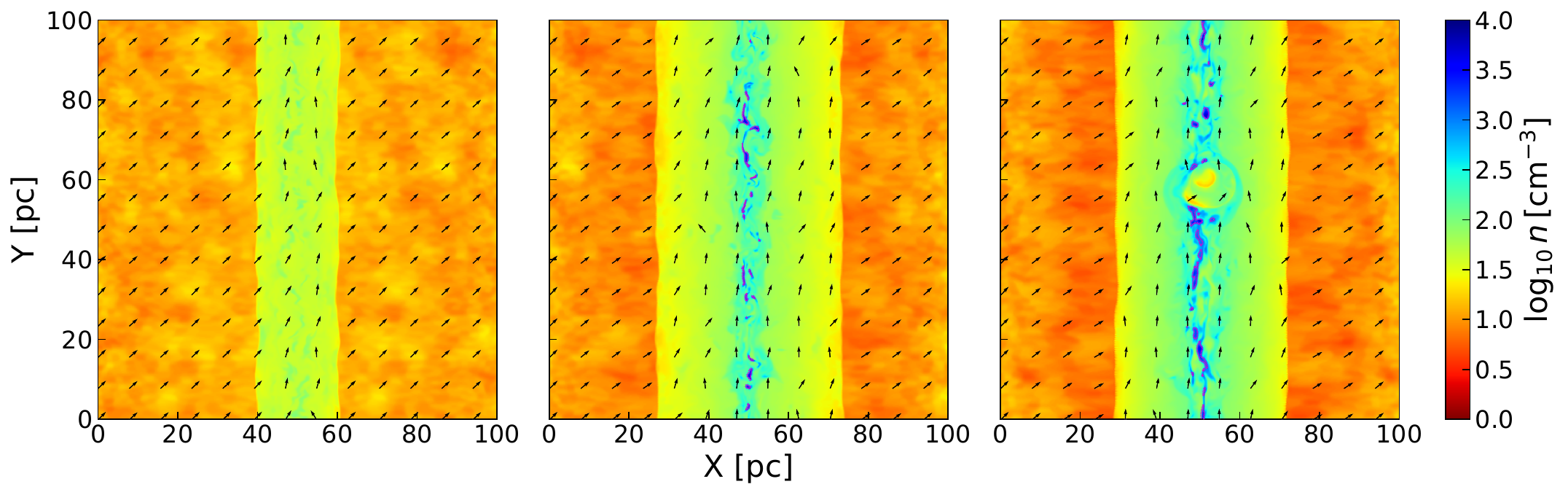}}
\caption{
Distributions of the gas number density in the fiducial model Zm2G100.
Shown are two-dimensional density slices in the $x$–$y$ plane at $z = 20\,\mathrm{pc}$ at $t=2.5$, $10$, and $17.5~\mathrm{Myr}$ (from left to right), 
illustrating the time evolution of the gas distribution and the formation of dense clumps in the post-shock region.
The arrows indicate only the projected direction of the magnetic field.
Magenta dotted contours indicate the density threshold
$n_{\rm th}=10^3~\mathrm{cm}^{-3}$ used to identify clumps. 
\label{fig:Rho2D}
}
\end{figure*}

The results of the gas collision in the fiducial model (Zm2G100) are shown in Figure~\ref{fig:Rho2D}, which presents two-dimensional density maps in the $x$-$y$ plane at $z = 20\,\mathrm{pc}$ at
$t=2.5, 10,$ and $17.5$ Myr (left to right), showing the development of dense gas clouds in the post-shock region.
The arrows in Figure~\ref{fig:Rho2D} indicate the direction of the magnetic field projected onto the $x$--$y$ plane. The fact that the magnetic field is inclined toward the shock front after shock passage indicates that it is a fast MHD shock. 

\begin{figure}[!t]
\centerline{
\includegraphics[clip, width=0.45\textwidth]{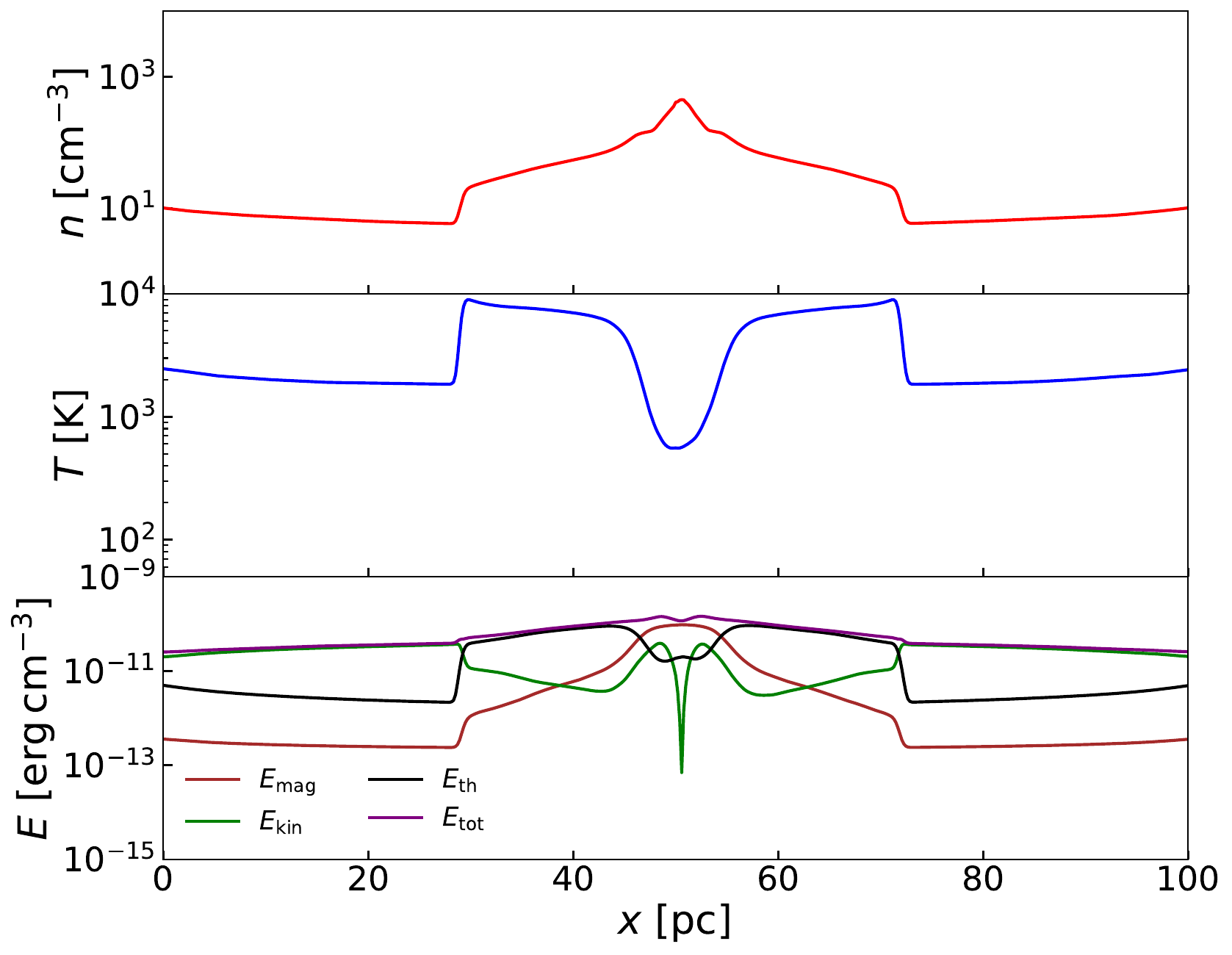}}
\caption{
One-dimensional profiles of the gas number density, temperature, and various energies along the $x$-direction at $t=17.5~\mathrm{Myr}$, obtained by averaging physical quantities over the $y$--$z$ plane. The bottom panel shows the magnetic (brown), kinetic (green), thermal (black), and total (purple) energy densities.
\label{fig:1D}
}
\end{figure}

Figure~\ref{fig:1D} shows one-dimensional profiles along the $x$-direction at $t=17.5~\mathrm{Myr}$, obtained by averaging the physical quantities over the $y$--$z$ plane. The top panel shows the number density, while the middle panel shows the gas temperature. The bottom panel presents the energy densities, with the brown, green, black, and purple lines corresponding to the magnetic, kinetic, thermal, and total energy densities, respectively.
The figure illustrates the typical structure of the shock front and the post-shock region. 

\begin{figure*}[!t]
\centerline{
\includegraphics[clip, width=0.8\textwidth]{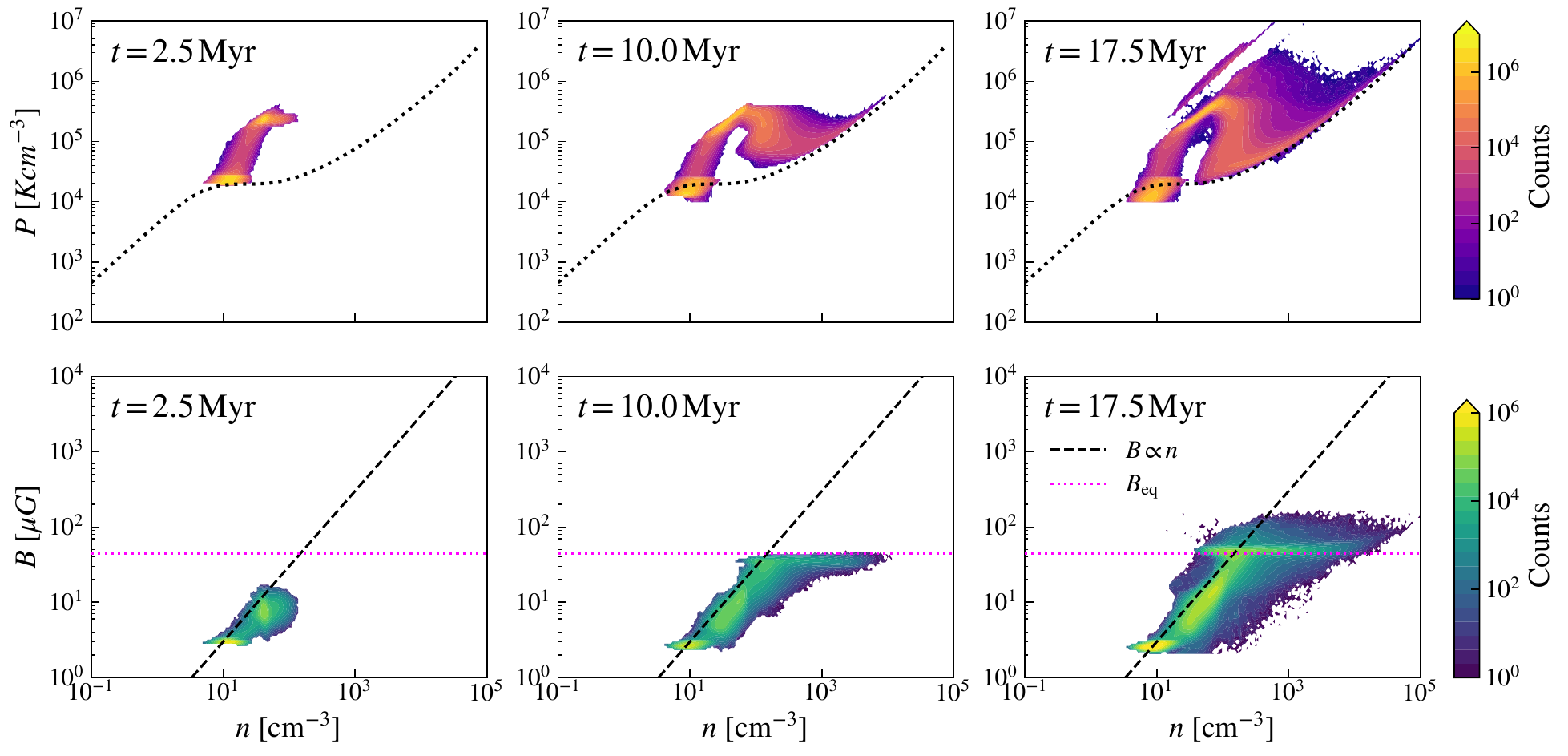}}
\caption{
Density-pressure (top) and density-magnetic-field (bottom) phase diagrams of the post-shock gas. Panels from left to right correspond to $t=2.5$, $10$, and $17.5~\mathrm{Myr}$. Colors indicate the number of numerical cells in each bin. The dotted lines in the top panels show the thermal equilibrium states.
In the bottom panels, the black dashed line indicates the relation $B \propto n$, while the pink dotted line indicates the magnetic field strength at which the magnetic pressure equals the upstream ram pressure. 
The evolution toward thermal equilibrium and magnetic-pressure support is clearly seen.
\label{fig:PB-n}
}
\end{figure*}

To better understand the physical state at each stage in Figure~\ref{fig:Rho2D}, Figure~\ref{fig:PB-n} shows phase diagrams of pressure and magnetic field strength as functions of density (top and bottom panels, respectively). From left to right, the panels correspond to 
$t=2.5, 10$, and $17.5$ Myr, as in Figure~\ref{fig:Rho2D}. The color scale indicates the number of numerical cells in each bin, and the dotted lines in the top panels denote the thermal equilibrium state in the fiducial model.

Initially, the gas is in thermal equilibrium at a density of $n = 10~\mathrm{cm^{-3}}$ with a magnetic field strength of $3~\mu\mathrm{G}$.
The passage of the shock compresses and heats the gas, increasing both its density and pressure in the post-shock region (Figure~\ref{fig:PB-n}, left panels).
Subsequently, the gas loses thermal pressure through radiative cooling on a timescale that can be estimated as
\begin{equation}
\begin{split}
t_\mathrm{cool}\sim0.24~\mathrm{Myr}
\left(\frac{Z}{10^{-2}~Z_\odot} \right)^{-1}
\left(\frac{n_\mathrm{ps}}{40~\mathrm{cm^{-3}}} \right)^{-3/2} \\
\times
\left(\frac{P_\mathrm{ps}/k_\mathrm{B}}{P_\mathrm{0}/k_\mathrm{B}=1.2\times 10^5~\mathrm{K~cm^{-3}}} \right)^{1/2},
\end{split}
\label{eq:tcool}
\end{equation}
where the subscript “ps” indicates post-shock quantities.
In the post-shock region, the gas evolves approximately at constant pressure set by the ram pressure of the upstream flow, and, as the temperature decreases, it moves toward progressively higher densities. 
Note that the isobaric cooling time is longer than the isochoric one by a factor of the adiabatic index, but this difference is only of order unity. 

During this compression, the magnetic field strength increases due to flux freezing, resulting in enhanced magnetic pressure. This is supported by Figure~\ref{fig:1D}, where the magnetic energy dominates in the cooled post-shock gas, and by Figure~\ref{fig:Rho2D}, which demonstrates a substantial change in the magnetic field orientation in the post-shock region. 
Once the magnetic pressure in the post-shock region becomes comparable to the upstream ram pressure, further compression is suppressed, which is evident in Figure~\ref{fig:1D} from the comparable post-shock magnetic and upstream kinetic energy densities. 
Thereafter, the post-shock gas evolves nearly isochorically toward the thermal equilibrium curve. This evolution is essentially the same as that reported for the solar-metallicity case by \cite{inoue2008two, inoue2009two}. 
The corresponding magnetic field strength is given by \citep{maeda2021formation}
\begin{equation}
\bar{B}_{\perp} \sim 44\ \mu \mathrm{G}
\left(\frac{v_{\mathrm{sh}}}{20\ \mathrm{km\ s^{-1}}}\right)
\left(\frac{n_{0}}{10\ \mathrm{cm^{-3}}}\right)^{1/2}.
\label{eq:shockjump-b}
\end{equation}
This characteristic field strength (shown by the pink horizontal dotted line) is evident in the bottom panels of Figure~\ref{fig:PB-n} (middle and right panels), where the magnetic field approaches and settles at this level as the post-shock gas evolves. 
The corresponding gas density can be roughly estimated from flux freezing and is expected to be
\begin{equation}
\bar{n}
\sim
1.48\times10^{2}\,
\mathrm{cm}^{-3}
\left(\frac{v_{\rm sh}}{20~\mathrm{km~s^{-1}}}\right)
\left(\frac{n_0}{10~\mathrm{cm}^{-3}}\right)^{3/2}
\left(\frac{B_{0,\perp}}{3~\mu\mathrm{G}}\right)^{-1}
,
\label{eq:shockjump-n}
\end{equation}
which yields $\bar n \simeq 1.48\times10^2~\mathrm{cm^{-3}}$ for our fiducial model (see Figure~\ref{fig:n-hist}). 
At this density, the free-fall timescale is $\sim 3.8~\mathrm{Myr}$, exceeding the cooling timescale. Thus, the gas reaches thermal equilibrium before significant gravitational contraction occurs. 

In the post-shock \ion{H}{1} gas, rapid radiative cooling renders the gas thermally unstable \citep{field1965thermal,schwarz1972formation,Koyama2000}. Under such conditions, small perturbations in density and temperature are amplified, as overdense regions cool more efficiently and lose pressure support, leading to further compression, while underdense regions remain warm and diffuse. This runaway process drives the gas to separate into a two-phase structure consisting of cold, dense clumps embedded in a warm, diffuse medium. The resulting clumpy structures are clearly visible in Figure~\ref{fig:Rho2D}.

These dense regions subsequently grow into more massive clumps through self-gravity, merging with one another as they evolve. Their subsequent evolution is discussed in more detail in Section~\ref{sec:clump}. Within these clumps, continued gravitational contraction eventually leads to star formation. Massive stars formed in these environments, particularly those with masses of $\sim 10$--$20~\mathrm{M_\odot}$, exert strong feedback on their surroundings through radiative heating, radiation pressure, stellar winds, and ultimately supernova explosions.
In the present simulations, we focus on radiative heating, in particular photoionization heating by ultraviolet radiation, which plays a dominant role in regulating the thermal state of the gas. The hot gas produced by this feedback is already visible in the upper right panel of Figure~\ref{fig:PB-n}.

\subsubsection{Dependence on metallicity and UV radiation field}
\begin{figure*}[!t]
\centerline{
\includegraphics[clip, width=0.99\textwidth]{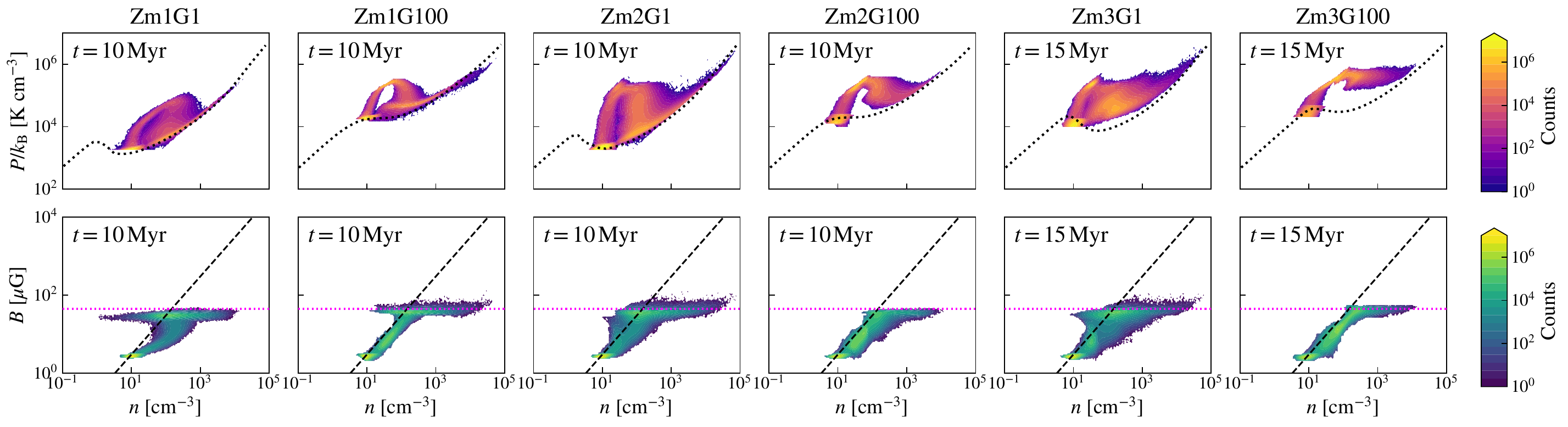}}
\caption{
Same as Figure~\ref{fig:PB-n}, but for different parameter sets. Panels from left to right correspond to the Zm1G1, Zm1G100, Zm2G1, Zm2G100, Zm3G1, and Zm3G100 models. Here, ``Zm1--Zm3'' denote the gas metallicity ($Z = 10^{-1}$--$10^{-3}~\mathrm{Z_\odot}$), while ``G1'' and ``G100'' indicate the strength of the ultraviolet radiation field ($G_\mathrm{UV} = 1$ and $100~G_0$, respectively). 
\label{fig:PB-n-parameters}
}
\end{figure*}

We next examine how the evolution depends on the model parameters. Figure~\ref{fig:PB-n-parameters} shows the evolution of the gas for different parameter sets in the same format as in Figure~\ref{fig:PB-n}. From left to right, the panels correspond to the Zm1G1, Zm1G100, Zm2G1, Zm2G100, Zm3G1, and Zm3G100 models. Recall that, in these model names, ``Zm1--Zm3'' denote the gas metallicity ($Z = 10^{-1}$--$10^{-3}~\mathrm{Z_\odot}$), while ``G1'' and ``G100'' indicate the strength of the ultraviolet radiation field ($G_\mathrm{UV} = 1$ and $100~G_0$, respectively). Other parameters, including the initial density, magnetic field strength, and collision velocity, are kept fixed (see Table~\ref{tab:models}).

In all cases, the gas follows a broadly similar evolutionary track and eventually settles onto the thermal equilibrium curve, as in the fiducial model. 
Since the shape of this curve depends on the model parameters, the final temperature differs among the models.

The equilibrium temperature at the characteristic post-shock densities ($n\sim10^2$--$10^3~\mathrm{cm^{-3}}$) is primarily determined by the balance between photoelectric heating and metal-line cooling. Both the heating and cooling rates scale approximately linearly with metallicity because the photoelectric heating rate is proportional to the dust abundance, while the metal-line cooling rate scales with the metal abundance at these densities (see Figure~\ref{fig:Theq}). Consequently, their ratio depends only weakly on $Z$. In contrast, the FUV radiation field $G_\mathrm{UV}$ primarily regulates the heating rate, while its direct effect on the cooling rate is comparatively weak. As a result, increasing $G_\mathrm{UV}$ shifts the thermal balance toward higher temperatures. This behavior is reflected in Figure~\ref{fig:PB-n-parameters}, where the thermal equilibrium curves shift systematically toward higher temperatures with increasing $G_\mathrm{UV}$ at $n\sim10^2$--$10^3~\mathrm{cm^{-3}}$.

The bottom panels of Figure~\ref{fig:PB-n-parameters} show the evolution of the magnetic field strength. As in the fiducial model, the magnetic field strength in all models converges to the value set by the upstream ram pressure once radiative cooling becomes efficient, indicating that the post-shock gas is primarily supported by magnetic pressure in this regime.

\subsection{Dense clump formation in the post-shock region \label{sec:clump}}

Thermal instability in the post-shock region leads to the formation of numerous small, dense clumps. These clumps are not static, but instead evolve dynamically through gravitational interactions, merging with one another and accreting gas from their surroundings, thereby growing into more massive structures \citep[e.g.,][]{vazquez2017hierarchical,zamora2018magnetic,maeda2021formation,maeda2024impact}.

In this section, we focus on the characteristic mass scale of these clumps in the post-shock layer and discuss how they evolve toward the formation of star clusters. We define a clump as an isolated region with gas density $n > 10^3~\mathrm{cm^{-3}}$.

\subsubsection{Fiducial Model (Zm2G100)}
\begin{figure}[!t]
\centerline{
\includegraphics[clip, width=0.5\textwidth]{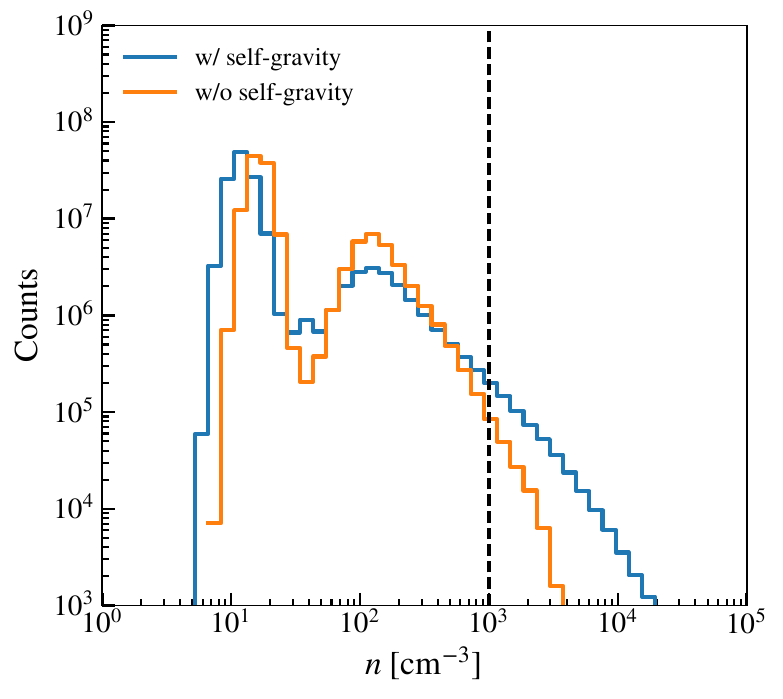}}
\caption{
Distribution of gas density in the post-shock region of the Zm2G100 model at $t = 10~\mathrm{Myr}$, shown as the number of computational cells per density bin. This therefore represents a volume-weighted density distribution. The blue and orange lines represent the fiducial model and a model without self-gravity, respectively. The inclusion of self-gravity produces a more extended high-density tail, highlighting its role in promoting the formation of dense gas structures.
\label{fig:n-hist}
}
\end{figure}

Figure~\ref{fig:n-hist} shows the volume-weighted distribution of gas density in the post-shock region at $t = 10~\mathrm{Myr}$. The blue line represents the fiducial model, while the orange line shows the result of a model in which self-gravity is turned off to clarify its effects.
In both cases, gas accumulates at densities of $n \sim 148~\mathrm{cm^{-3}}$, corresponding to the density reached by the balance between ram pressure and amplified magnetic pressure (Equation~\ref{eq:shockjump-n}).
However, the high-density tail of the distribution differs significantly between the two models. In the model without self-gravity, thermal instability can produce high-density gas up to 
$\sim 10^3~\mathrm{cm^{-3}}$. 
The model including self-gravity develops a more extended high-density tail, up to 
$\gtrsim 10^4~\mathrm{cm^{-3}}$, 
indicating the presence of a larger amount of dense gas compared to the model without self-gravity.
This suggests that self-gravity plays a crucial role in the formation and growth of the densest structures, where more massive clumps emerge.

\begin{figure}[!t]
\centerline{
\includegraphics[clip, width=0.5\textwidth]{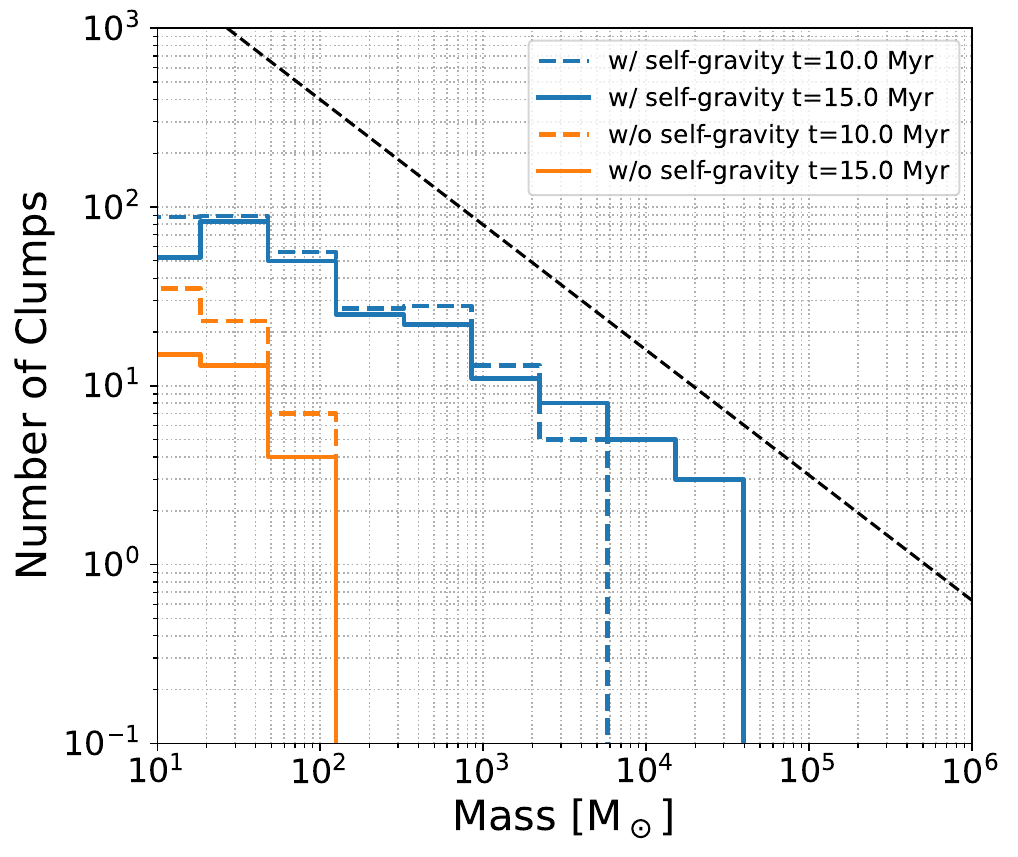}}
\caption{
Clump mass functions in the post-shock layer at $t = 10$ (dashed) and $15~\mathrm{Myr}$ (solid). 
Colors distinguish models with (blue) and without (orange) self-gravity.
\label{fig:CMF}
}
\end{figure}

Figure~\ref{fig:CMF} shows the clump mass function in the post-shock layer at two epochs, $t = 10$ and $15~\mathrm{Myr}$. As in Figure~\ref{fig:n-hist}, the colors distinguish the models with and without self-gravity, while dashed and solid lines correspond to $t = 10$ and $15~\mathrm{Myr}$, respectively. 
At each epoch, the model including self-gravity produces systematically more massive clumps than the model without self-gravity.
In the self-gravitating model, the upper end of the clump mass function shifts to higher masses from $t = 10$ to $15~\mathrm{Myr}$, showing that more massive clumps gradually form as the system evolves. 

\begin{figure}[!t]
\centerline{
\includegraphics[clip, width=0.5\textwidth]{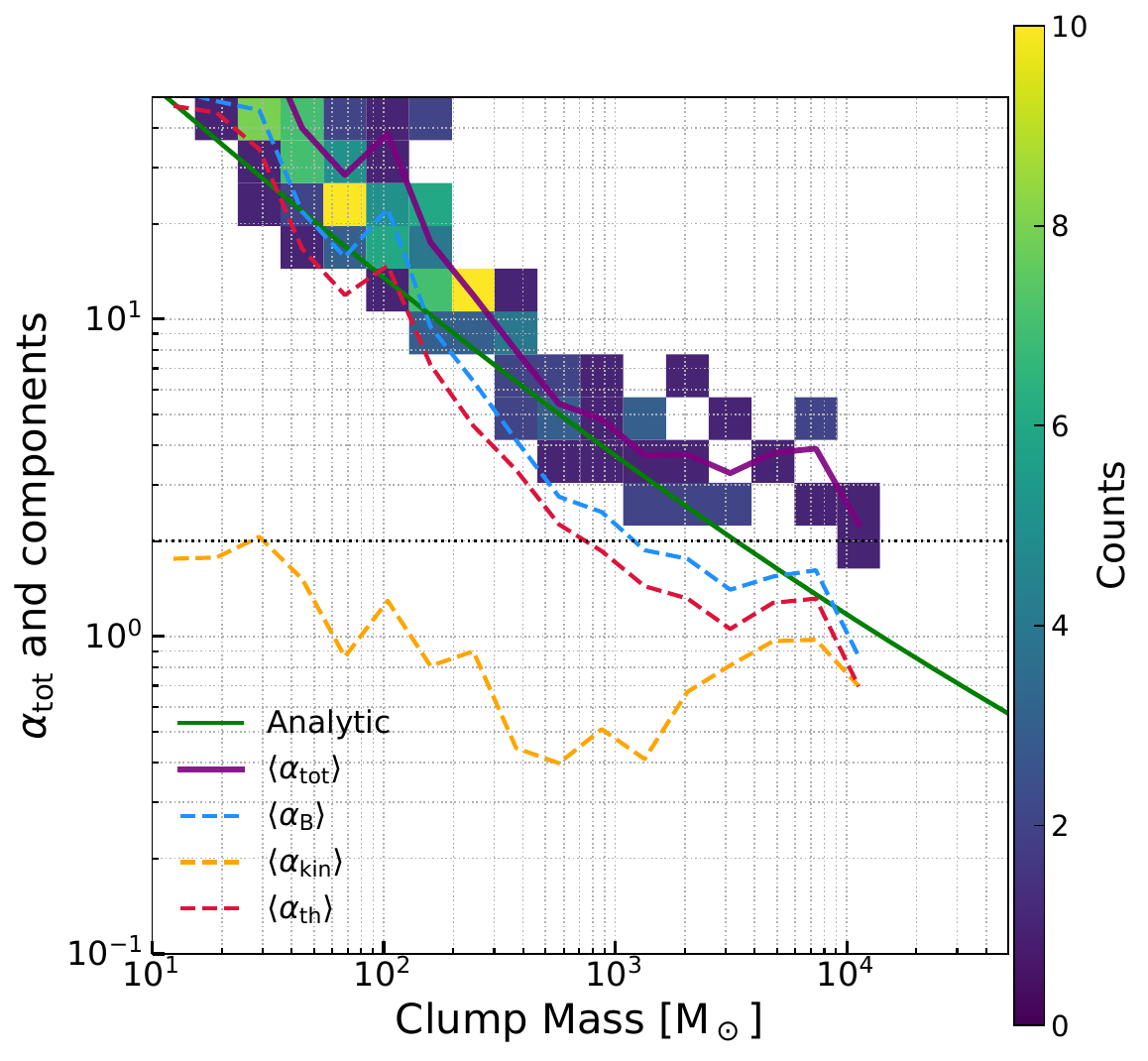}}
\caption{
Virial parameter as a function of clump mass for the fiducial model.
The background color scale shows the number of clumps in each bin, while the solid and dashed lines represent the mass-binned mean values. The different colors correspond to the total (purple), magnetic (blue), kinetic (orange), and thermal (red) contributions to the virial parameter.
The green line shows the analytic virial parameter (Equation~\ref{eq:vir}).
The snapshot shown is one time frame before the onset of star formation ($t_\mathrm{SF}$) given in Table~\ref{tab:prm}. 
\label{fig:alpha}
}
\end{figure}

To assess the gravitational stability of the formed clumps and identify the dominant sources of their support, we show the virial parameters of the clumps as a function of clump mass in Figure~\ref{fig:alpha}. The background color scale indicates the number of clumps in each mass--virial parameter bin, while the solid purple line and the dashed blue, orange, and red lines represent the mass-binned mean values of the total, magnetic, kinetic, and thermal contributions to the virial parameter, respectively.
The results are evaluated using the snapshot at $t=t_{\rm SF}-\Delta t_{\rm out}$, where $\Delta t_{\rm out}$ is the time interval between consecutive snapshots and $t_{\rm SF}$ is the onset time of star formation in the simulation domain (see Table~\ref{tab:prm}). This choice avoids the effects of stellar feedback. 

The virial parameters are defined in terms of the thermal, kinetic, magnetic, and gravitational energies as
\begin{equation}
\alpha_{\mathrm{th}}=\frac{2 \mathcal{E}_{\mathrm{th}}}{-\mathcal{E}_{\mathrm{grv}}}, \quad
\alpha_{\mathrm{kin}}=\frac{2 \mathcal{E}_{\mathrm{kin}}}{-\mathcal{E}_{\mathrm{grv}}}, \quad
\alpha_{\mathrm{B}}=\frac{\mathcal{E}_{\mathrm{B}}}{-\mathcal{E}_{\mathrm{grv}}},
\end{equation}
and
\begin{equation}
\alpha_{\mathrm{tot}}=\alpha_{\mathrm{th}}+\alpha_{\mathrm{kin}}+\alpha_{\mathrm{B}}.
\end{equation}
The corresponding energies are computed by integrating over each clump as
\begin{equation}
\mathcal{E}_{\mathrm{th}}=\frac{3}{2}\int P dV,
\end{equation}
\begin{equation}
\mathcal{E}_{\mathrm{kin}}=\frac{1}{2}\int \rho (\boldsymbol{u}-\boldsymbol{u}_{\mathrm{c}})^{2} dV,
\end{equation}
\begin{equation}
\mathcal{E}_{\mathrm{B}}=\int \frac{\boldsymbol{B}^{2}}{8\pi} dV,
\end{equation}
\begin{equation}
\mathcal{E}_{\mathrm{grv}}=-\int \rho (\boldsymbol{r}-\boldsymbol{r}_{\mathrm{c}})\cdot\nabla\Phi dV,
\end{equation}
where, $\boldsymbol{r}_{\mathrm{c}}$ and $\boldsymbol{u}_{\mathrm{c}}$ denote the center-of-mass position and mean velocity of each clump, respectively.
This decomposition allows us to quantify the relative importance of thermal, turbulent, and magnetic support in clumps of different masses.
By construction, the threshold for gravitational boundedness corresponds to $\alpha_{\rm th}+\alpha_{\rm kin}\simeq 2$ for thermal and kinetic support following the virial theorem, whereas $\alpha_{\rm B}\simeq 1$ for magnetic support.
Therefore, clumps with support parameters below these thresholds are generally gravitationally bound and prone to collapse, although the relevant threshold depends on the dominant support mechanism.

From Figure~\ref{fig:alpha}, we find that low-mass clumps with $M_{\rm cl} \lesssim 10^3~M_\odot$ are generally gravitationally stable. Their dominant support comes from magnetic pressure, while thermal pressure also provides a non-negligible contribution of comparable order.
This behavior is consistent with the strong amplification of the magnetic field in the shocked sheet due to radiative cooling. 
By contrast, kinetic support is relatively unimportant for such low-mass clumps. 
This is consistent with the results of \citet{inoue2009two} and \citet{iwasaki2019early}, who showed that when the angle between the upstream magnetic field and the inflow direction $\theta$ exceeds the critical angle $\theta_\mathrm{cr}$ (see Equation~\ref{eq:theta_cr} for its estimate), the shock-amplified magnetic field suppresses turbulent motions.
In our model, where $\theta = 45^\circ$ exceeds the critical angle $\theta_\mathrm{cr} \simeq 24^\circ$, the same magnetically dominated regime is realized.

As the clump mass increases, the relative importance of self-gravity becomes larger, and clumps with $M_{\rm cl} \gtrsim 10^3~M_\odot$ tend to become gravitationally unstable. 
In summary, low-mass clumps are strongly stabilized by magnetic and thermal support, whereas more massive clumps can collapse as self-gravity becomes increasingly dominant. In Section~\ref{cp:Dis}, we construct a model to predict the characteristic mass scale above which clumps become gravitationally unstable as a function of the physical parameters.

\subsubsection{Dependence on model parameters}
\begin{figure*}[!t]
\centerline{
\includegraphics[clip, width=0.8\textwidth]{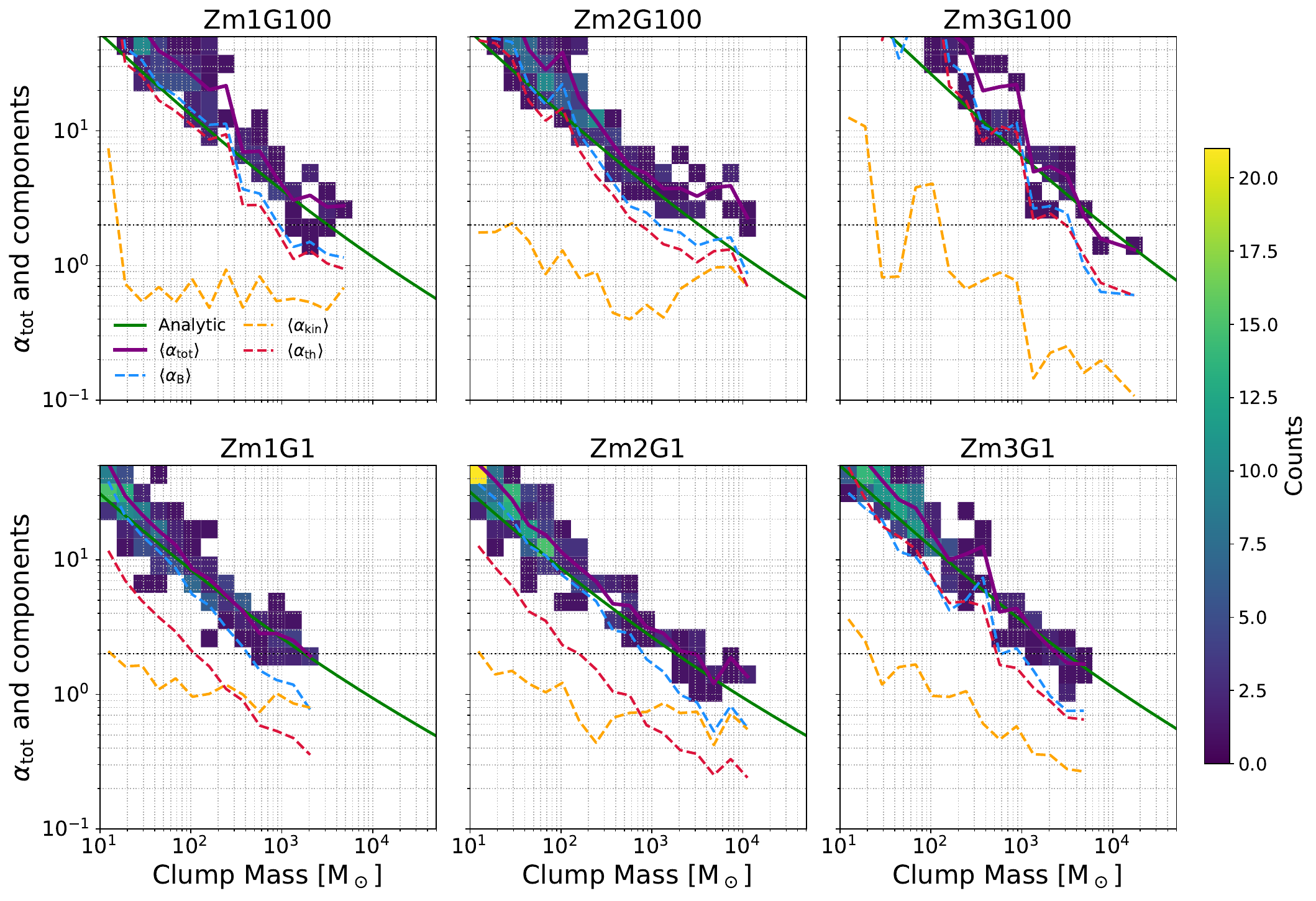}}
\caption{
Virial parameter as a function of clump mass for different parameter sets. 
The format is the same as in Figure~\ref{fig:alpha}. 
The clump properties are evaluated just before the onset of star formation in each model (see Table~\ref{tab:prm}). 
The top and bottom panels correspond to $G_\mathrm{UV} = 100~G_0$ and $G_\mathrm{UV} = G_0$, respectively, while from left to right the panels show metallicities of $Z = 10^{-1}, 10^{-2},$ and $10^{-3}~Z_\odot$. Green lines indicate the analytic estimate of the virial parameter, computed using the temperature shown in Figure~\ref{fig:clump_temp}.
In all models, magnetic support dominates the virial balance, indicating that the clump stability is primarily set by dynamical conditions rather than metallicity.
\label{fig:alpha_6panels}
}
\end{figure*}

We now examine how the properties of dense clumps depend on metallicity and the strength of the UV radiation field, and compare the results with those obtained for the fiducial model in Section 3.2.1.
A key result is that the overall behavior identified in the fiducial model remains largely unchanged across all parameter sets. In particular, the virial balance of clumps is consistently dominated by magnetic support, while the kinetic contribution remains subdominant. Furthermore, massive clumps tend to become gravitationally unstable, as in the fiducial case. These results indicate that the basic picture of clump formation, i.e., magnetic-pressure-regulated compression followed by gravitational growth, is robust against variations in metallicity and UV radiation field strength.

Figure~\ref{fig:alpha_6panels} shows the virial parameter as a function of clump mass for different parameter sets, in the same format as Figure~\ref{fig:alpha}.
The top and bottom panels correspond to $G_\mathrm{UV}/G_0 = 100$ and $1$, respectively, while from left to right the panels show metallicities of $Z/Z_\odot = 10^{-1}, 10^{-2},$ and $10^{-3}$.
As in the fiducial case, the dominant contribution to the virial parameter arises from magnetic pressure in all models. This behavior reflects the fact that radiative cooling is highly efficient, allowing the gas to cool and compress to higher densities. As a result, the magnetic field is amplified through flux freezing until the magnetic pressure becomes comparable to the upstream ram pressure, largely independent of metallicity.
The kinetic contribution is subdominant in all cases, because the amplified magnetic field suppresses turbulent motions within the clumps. As a result, the internal support of the clumps is governed primarily by magnetic pressure, which is set by the dynamical conditions of the collision rather than by the thermodynamic properties of the gas.

In contrast to the magnetic and kinetic components, the thermal contribution exhibits a systematic dependence on the UV radiation field strength. For weak radiation fields ($G_\mathrm{UV} = G_0$), the thermal support is negligible compared to magnetic support, whereas for strong radiation fields ($G_\mathrm{UV} = 100~G_0$), it can become non-negligible. However, even in such cases, thermal support never exceeds magnetic support, and thus does not qualitatively alter the overall stability of the clumps.

\begin{figure}[!t]
\centerline{
\includegraphics[clip, width=0.45\textwidth]{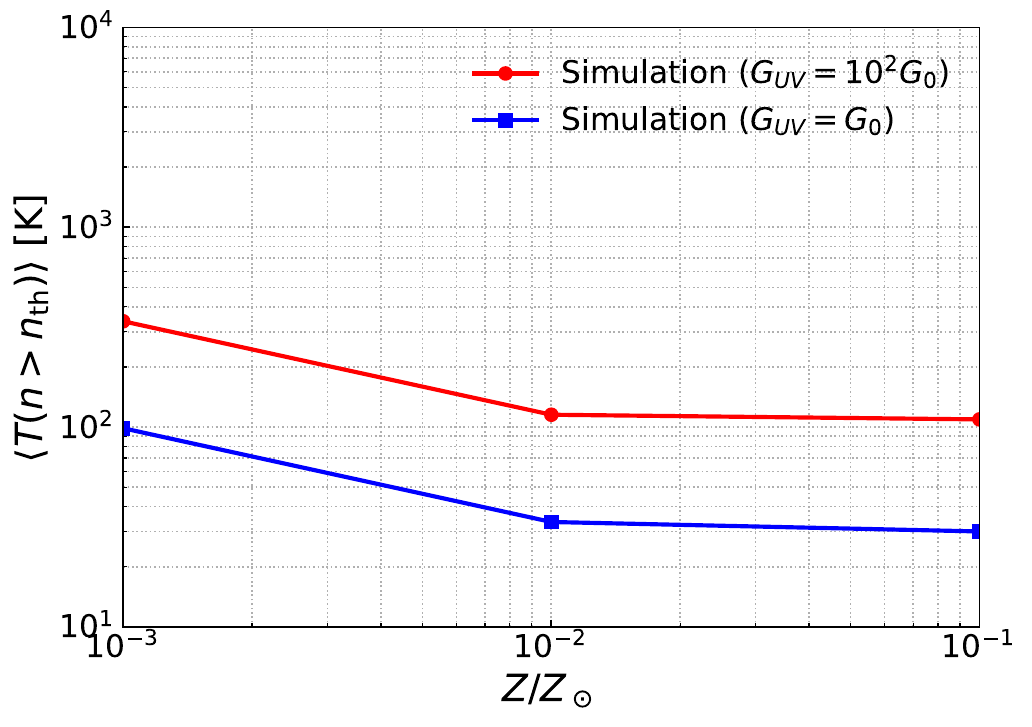}}
\caption{
Metallicity dependence of the gas temperature in dense regions ($n \ge n_\mathrm{th} = 10^3~\mathrm{cm^{-3}}$). Symbols show the simulation results, with solid lines connecting the data points. Red and blue colors correspond to models with $G_\mathrm{UV} = 100~G_0$ and $G_\mathrm{UV} = G_0$, respectively. 
\label{fig:clump_temp}
}
\end{figure}

The origin of this behavior can be understood from the thermal balance of the gas.
Figure~\ref{fig:clump_temp} shows the average temperature of dense gas with number density
$n \ge n_\mathrm{th} = 10^3~\mathrm{cm^{-3}}$ as a function of metallicity.
The filled circles and squares represent the simulation results, while the solid lines connect the data points.
Red and blue symbols correspond to models with
$G_\mathrm{UV}=100~G_0$ and $G_\mathrm{UV}=G_0$, respectively.
At densities of $n\sim10^3~\mathrm{cm^{-3}}$, the dominant heating mechanism is photoelectric heating by dust grains, whereas the cooling is primarily provided by metal-line emission, such as \ion{C}{2} and \ion{O}{1}, for $Z\gtrsim10^{-2}~Z_\odot$.
Consequently, the gas temperature is determined by the balance between these heating and cooling processes.
Indeed, as shown in Figure~\ref{fig:clump_temp}, temperature depends only weakly on metallicity, particularly for $Z\gtrsim10^{-2}~Z_\odot$, whereas it increases systematically with the UV radiation field strength.
We note, however, that the metallicity dependence of the temperature may be affected by the increasing relative importance of cosmic-ray heating over photoelectric heating at low metallicities.

\begin{figure*}[!t]
\centerline{
\includegraphics[clip, width=0.8\textwidth]{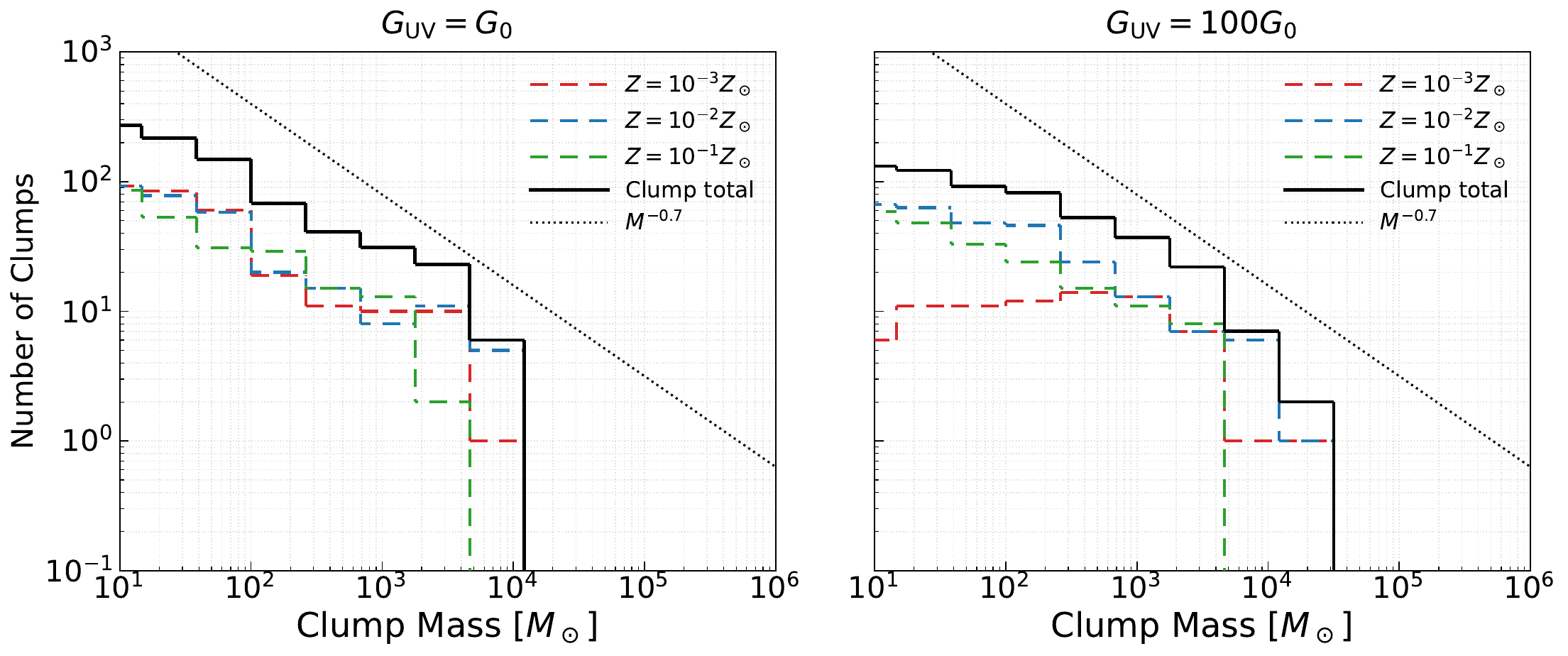}}
\caption{
Clump mass distributions for different FUV radiation intensities.
The left and right panels show the results for $G_{\rm UV}=G_0$ and $100G_0$, respectively.
Green, blue, and red lines correspond to $Z=10^{-1}Z_\odot$, $10^{-2}Z_\odot$, and $10^{-3}Z_\odot$, respectively.
Black solid lines show the sum of the mass distributions over the three metallicities.
The black dotted lines indicate a reference power law proportional to $M^{-0.7}$.
\label{fig:CF-metal}
}
\end{figure*}

To examine whether the UV-dependent thermal pressure support affects the clump mass distributions, Figure~\ref{fig:CF-metal} compares the results for two FUV radiation intensities.
The left and right panels show the results for $G_{\rm UV}=G_0$ and $G_{\rm UV}=100~G_0$, respectively.
Colors indicate metallicity, with green, blue, and red corresponding to $Z=10^{-1}~Z_\odot$, $10^{-2}~Z_\odot$, and $10^{-3}~Z_\odot$, respectively.
The black lines represent the clump mass distributions summed over the three metallicities, allowing a clearer comparison of the overall FUV dependence.
Overall, the clump mass distributions are broadly similar between the two FUV intensities.
However, the maximum clump masses tend to be slightly larger in the stronger FUV radiation field, while low-mass clumps are slightly less numerous, particularly at $Z=10^{-3}~Z_\odot$.
These differences may be partly attributed to the enhanced thermal pressure support under stronger FUV radiation fields.
Similarly, clump masses tend to be slightly higher in models with lower $Z$. 
We discuss this possibility in more detail in Section 4.1.

We note, however, that if the partitioning of metals between the gas phase and dust grains varies with metallicity, rather than following a fixed (solar-scaled) proportion, the temperature may retain a residual dependence on metallicity due to the decoupling of heating and cooling processes. 
Observationally, low-metallicity galaxies exhibit a broken power-law dependence of the gas-to-dust ratio on metallicity, with a significantly steeper slope below a critical metallicity \citep{Remy-Ruyer2014}.
This suggests that the dust-to-metal ratio is likely not constant, particularly in low-metallicity environments. 
Despite these uncertainties in the thermal equilibrium temperature, our results indicate that the internal structure and stability of clumps are governed primarily by magnetic and dynamical processes, with thermodynamic effects playing a secondary role. 
Consequently, our simulations suggest that the characteristic mass scale for gravitational instability depends only weakly on metallicity, while showing a modest dependence on the radiation field via its effect on thermal pressure.

\section{Discussion \label{cp:Dis}}
\subsection{Characteristic mass scale of star clusters in the post-shock layer}
Our results suggest that the mass scale at which clumps become gravitationally unstable, and thus capable of forming massive star clusters, depends on the collision parameters. 
Although our previous study \citep{maeda2021formation,maeda2024impact} assumed solar metallicity, it explored collisions with higher velocities ($100~\mathrm{km~s^{-1}}$) and different initial densities ($1$ and $10~\mathrm{cm^{-3}}$) and magnetic field strengths ($1$ and $3~\mathrm{\mu G}$). 
In some of those models, the resulting clumps reached masses exceeding $10^5~M_\odot$, significantly larger than those obtained in the present study, reflecting the stronger ram pressure associated with the collisions. 
To understand this dependence, we construct a simple analytic model and compare its predictions with our numerical results and observational data.

We approximate each clump as a spherical object with uniform internal properties characterized by mean quantities. Under this assumption, the thermal, kinetic, magnetic, and gravitational energies of a clump with mass $M_\text{cl}$ can be estimated as
\begin{align}
\mathcal{E}_{\rm th,cl} &= \frac{3}{2} M_{\rm cl} c_s^2, \\
\mathcal{E}_{\rm kin,cl} &= \frac{3}{2} M_{\rm cl} \delta v_{\rm cl}^2, \\
\mathcal{E}_{\rm mag,cl} &= \frac{B_{\rm cl}^2}{8\pi} V_{\rm cl}, \\
\mathcal{E}_{\rm grv,cl} &\simeq - \frac{3}{5} \frac{G M_{\rm cl}^2}{R_{\rm cl}},
\end{align}
where $c_s$ is the mean sound speed, $\delta v_{\rm cl}$ is the internal velocity dispersion, $B_{\rm cl}$ is the mean magnetic field strength, and $V_{\rm cl}$ is the volume of the clump. 
The mean density is defined as $\rho_{\rm cl} = M_{\rm cl}/V_{\rm cl}$. The characteristic size of a clump is given by
\begin{equation}
R_{\rm cl} = \left( \frac{3 V_{\rm cl}}{4\pi} \right)^{1/3}.
\end{equation}

When the magnetic field is inclined with respect to the shock normal and radiative cooling is efficient, compression amplifies the magnetic field until the magnetic pressure becomes comparable to the upstream ram pressure, after which magnetic pressure prevents further compression. The magnetic field strength in the post-shock layer can therefore be estimated from the balance
$\rho_0 v_0^2 = B_\mathrm{cl}^2/8\pi$, where $\rho_0$ and $v_0$ denote the density and velocity of the upstream gas, respectively.
Using this estimate for the magnetic field strength, the virial parameter of a clump can be written as
\begin{equation}
\alpha_{\rm tot} = \frac{5}{G} \left( \frac{3}{4\pi} \right)^{1/3} M_{\rm cl}^{-2/3} \rho_{\rm cl}^{-4/3}
\left(
\frac{1}{3} \rho_0 v_0^2
+ \rho_{\rm cl} \delta v_\mathrm{cl}^2
+ \rho_{\rm cl} c_s^2
\right).
\label{eq:vir}
\end{equation}
The first term in the parentheses represents the magnetic support provided by the post-shock magnetic field amplified up to the upstream ram pressure.

When the virial parameter approaches the critical value $\alpha_{\rm tot}=1$, the clumps become gravitationally unstable even in the presence of magnetic support. 
We therefore interpret the corresponding mass as the characteristic gas mass of the progenitors of massive star clusters. From Equation~(\ref{eq:vir}), this mass can be written as
\begin{equation}
M_\mathrm{cl}=\left[  \frac{5}{G} \left( \frac{3}{4\pi} \right)^{1/3}\rho_\mathrm{cl}^{-4/3}
\left(
\frac{1}{3} {\rho_0 v_0^2}
+ \rho_\mathrm{cl} \delta v_\mathrm{cl}^2 
+ \rho_\mathrm{cl} c_\mathrm{s}^2
\right)
\right]^{3/2}.
\label{eq:Mcl}
\end{equation}
\citet{kim2018modeling} developed a semi-analytic model for the SFE in molecular clouds that incorporates the effects of photoevaporation and reproduces their numerical results.
In their model, the SFE is given by
\begin{equation}
\epsilon_*=\left( \frac{2 \xi}{1+\sqrt{1+4\xi^2}} \right)^2,
\end{equation}
where $\xi=\Sigma/(\phi_\mathrm{t} \phi_\mathrm{ion} \Sigma_\mathrm{ion})$. Here, $\Sigma=M_\mathrm{cl}/(\pi R_\mathrm{cl}^2)$ is the initial surface density of the cloud, $\phi_\mathrm{ion}$ is the dimensionless evaporation rate, $\phi_\mathrm{t}$ is the evaporation timescale, and $\Sigma_\mathrm{ion}$ is the characteristic surface density associated with photoevaporation.
Using this relation, the final stellar mass of a cluster can be estimated from Equation~(\ref{eq:Mcl}) as
\begin{equation}
M_\mathrm{SC}=\epsilon_* M_\mathrm{cl}.
\label{eq:Msc}
\end{equation}

\citet{Kim2021star} investigated the effects of magnetic fields on the SFE by varying the initial virial parameter and mass-to-flux ratio, while keeping the initial cloud surface density fixed at $\Sigma_0\simeq80~M_\odot\,{\rm pc^{-2}}$.
Their simulations showed that stronger magnetic fields reduce the SFE.
In particular, for an initial mass-to-flux ratio of $\mu_{\Phi,0}=1$, the final SFE is approximately half that in the unmagnetized case.
In our study, the characteristic clump mass is determined primarily by the balance between self-gravity and magnetic support, with magnetic support dominating over thermal and turbulent support.
This suggests that the resulting critical clumps may have mass-to-flux ratios of order unity, $\mu_\Phi\sim1$.
Consequently, our estimates of star cluster masses may be overestimated by a factor of approximately two if magnetic suppression of the SFE is neglected.
However, the dependence of magnetic suppression of the SFE on cloud surface density has not been investigated in their study.
It therefore remains uncertain whether magnetic fields would reduce the SFE by a similar factor in clouds with higher surface densities.
Nevertheless, despite the possible factor-of-two uncertainty associated with magnetic suppression of the SFE, we consider Equation~(\ref{eq:Msc}) useful for obtaining approximate estimates of star cluster masses.

\begin{figure}[!t]
\centerline{
\includegraphics[clip, width=0.5\textwidth]{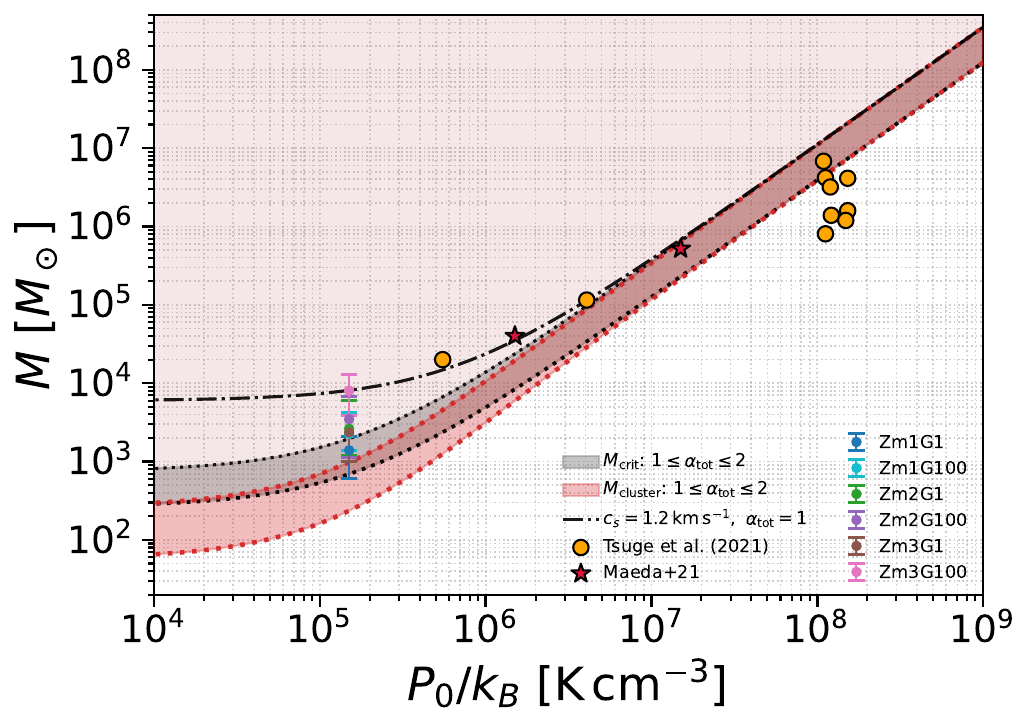}}
\caption{
Comparison of the semi-analytic estimates, numerical results, and observational data for the masses of clumps and star clusters formed in the post-shock layer. The darker black shaded region shows the critical clump mass predicted from Equation~(\ref{eq:Mcl}) for virial parameters in the range $1 < \alpha_{\rm tot} < 2$ as a function of the ram pressure. The darker red shaded region shows the corresponding star cluster mass estimated from Equation~(\ref{eq:Msc}) assuming the adopted star formation efficiency. The lighter shaded regions indicate the mass range of gravitationally unstable clumps with $\alpha_{\rm tot}<1$. The dot symbols represent the mean masses of gravitationally bound clumps ($\alpha_{\rm tot}<2$) formed in our simulations, with the error bars indicating the minimum and maximum clump masses. The star symbols show the clump masses obtained in our previous work \citep{maeda2021formation}, while the circles show the observational data 
for star clusters 
from \citet{tsuge2021formation2}. The dot-dashed line shows Equation~(\ref{eq:Mcl}) evaluated with $c_{\rm s}=1.2~{\rm km~s^{-1}}$, whereas the fiducial model adopts $c_{\rm s}=0.6~{\rm km~s^{-1}}$.
\label{fig:Mcrit}
}
\end{figure}

Figure~\ref{fig:Mcrit} shows the relations given by Equations~(\ref{eq:Mcl}) and (\ref{eq:Msc}). The darker gray shaded region indicates the critical mass range of clumps with virial parameters  $1 \leq \alpha_{\rm tot} \leq 2$, while the darker red shaded region represents the corresponding cluster mass range estimated using the SFE. 
This range of critical virial parameters is adopted to account for the limiting case in which magnetic support is negligible, where the corresponding critical mass is obtained by setting $\alpha_{\rm tot}=2$ in Equation~\eqref{eq:vir}.
The lighter shaded regions indicate the mass range of clumps that remain gravitationally unstable ($\alpha_{\rm tot}<1$) even in the presence of magnetic support.
The orange circles show observational data 
for star clusters 
from \citet{tsuge2021formation2}, the dot symbols represent the mean masses of gravitationally bound clumps ($\alpha_{\rm tot}<2$) formed in our simulations, with the error bars indicating the minimum and maximum clump masses, and the star symbols indicate the clump masses obtained in our previous work \citep{maeda2021formation}. 
We note that \citet{tsuge2021formation2} estimated the collision parameters assuming a collision angle of $\theta = 45^\circ$. Therefore, the inferred collision velocity and ram pressure may be subject to systematic uncertainties associated with the unknown viewing geometry.
Overall, the analytic relations agree well with both the numerical results and the observational data.
Since turbulent support was found to be negligible in our simulations, we set $\delta v_\mathrm{cl} = 0$ in the analytic estimate.
For the thermal support, we adopt a sound speed of $c_{\rm s}=0.6~{\rm km~s^{-1}}$, which is representative of the dense post-shock gas in the $G_\mathrm{UV}=100~G_0$ model.
Note that the flat portion at the low-mass end of Figure~\ref{fig:Mcrit} is set by the thermal support term in Equation~(\ref{eq:Mcl}). In the limit where the ram-pressure and turbulent terms are negligible, Equation~(\ref{eq:Mcl}) reduces to
\begin{equation}
M_{\rm cl,th}
\simeq
7.4\times10^2~M_\odot
\left(\frac{c_s}{0.6~{\rm km~s^{-1}}}\right)^3.
\end{equation}
This mass scale corresponds to the nearly constant minimum clump mass seen at the low-pressure end of Figure~\ref{fig:Mcrit}, which shifts to higher values for the $c_s=1.2~\mathrm{km\,s^{-1}}$ model (dot-dashed line). 
As shown in Figure~\ref{fig:CF-metal}, slightly larger maximum clump masses are found in the stronger FUV radiation field.
Enhanced thermal pressure support may partly contribute to this difference.

This trend indicates that a larger characteristic clump mass is required for gravitational instability in environments where magnetic support is enhanced by strong ram-pressure compression. The overall agreement between the analytic prediction, simulations, and observations suggests that magnetic-pressure-regulated fragmentation plays an important role in setting the characteristic mass scale of massive star clusters.

As discussed in Section 3.2.1, the scaling based on the strong post-shock magnetic field applies when the shock propagates at a finite angle with respect to the magnetic field. 
The corresponding critical angle has been estimated by \citet{iwasaki2019early} and \citet{iwasaki2022universal} as
\begin{equation}
\sin \theta_{\rm cr}
=
0.4
\left(
\frac{ n_0 }{10~{\rm cm}^{-3}}
\right)^{1/2}
\left(
\frac{v_\mathrm{sh}}{20~{\rm km~s}^{-1}}
\right)
\left(
\frac{B_0}{3~\mu{\rm G}}
\right)^{-1}
.
\label{eq:theta_cr}
\end{equation}
For our fiducial parameters, this yields a critical angle of
$\theta_{\rm cr} \simeq 24^\circ$.
When $\theta > \theta_{\rm cr}$, the post-shock magnetic pressure becomes comparable to the upstream ram pressure and regulates the compression of the shocked layer. In contrast, for $\theta < \theta_{\rm cr}$, turbulence is more strongly amplified than the magnetic pressure. However, such configurations occupy only a small fraction of random orientations, with a probability of $\sim 9\%$. Since our model adopts $\theta = 45^\circ$, it lies well within the magnetically dominated regime.

In deriving Equation~(\ref{eq:vir}), we assume that the gas cools sufficiently rapidly in the shock-compressed layer, allowing further gas compression and strong magnetic field amplification.
According to \citet{maeda2024impact}, massive gas clumps form over a few free-fall times of the shock-compressed layer.
For the parameters adopted in this study, the free-fall time is approximately $3.8~{\rm Myr}$, suggesting a characteristic clump formation timescale of order $10~{\rm Myr}$,  comparable to the star formation onset times ($t_{\rm SF}$) listed in Table~\ref{tab:prm}.
Using Equation~(\ref{eq:tcool}), the metal-line cooling time is estimated to be approximately $2.4~{\rm Myr}$ at $Z=10^{-3}Z_\odot$ under the adopted post-shock conditions, which is shorter than the clump formation timescale.
However, at $Z=10^{-4}Z_\odot$, the cooling time increases to approximately $24~{\rm Myr}$, exceeding the clump formation timescale.
This suggests that the assumption of efficient metal-line cooling may become invalid at metallicities below a few $\times10^{-4}Z_\odot$ for the physical conditions considered here.
The precise metallicity limit depends on the post-shock density, pressure, and the contributions of other cooling processes.
Further investigation is required to determine the applicability of our model in such extremely metal-poor environments.

\subsection{Environmental variations in the nature of the post-shock layer}
In Section~4.1, we have shown that the characteristic mass scale of star clusters is primarily set by magnetic field amplification in the post-shock layer, which in turn is regulated by the efficiency of radiative cooling. The environmental dependence of cluster formation can therefore be understood in terms of what cooling process controls the thermal evolution of the shocked gas.

As we show below, the dominant cooling mechanism switches between metal-line cooling and molecular hydrogen cooling depending on the gas metallicity and the strength of the ambient FUV radiation field. 

\begin{figure}[!t]
\centerline{
\includegraphics[clip, width=0.45\textwidth]{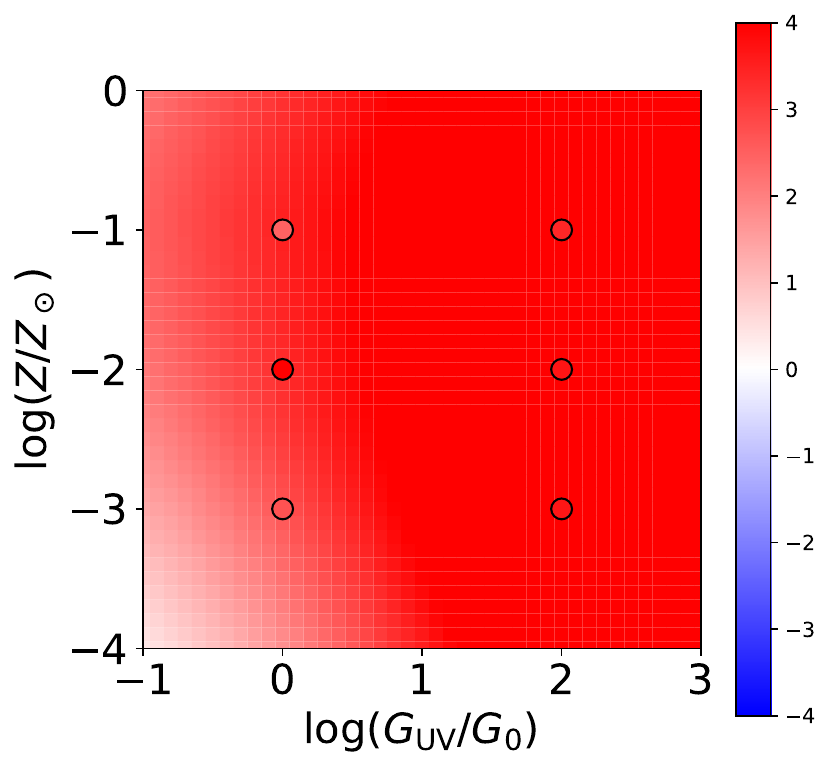}}
\caption{
Ratio of the metal-line cooling rate to the molecular hydrogen cooling rate on the $G_\mathrm{UV}$--$Z$ plane. Colors indicate the ratio, with red corresponding to metal-line cooling dominance and blue to H$_2$ cooling dominance. The vertical axis shows the gas metallicity normalized to the solar value, $Z/Z_\odot$, and the horizontal axis shows the FUV intensity normalized to the Habing flux, $G_\mathrm{UV}$. The results assume colliding flows with a velocity of $20~\mathrm{km~s^{-1}}$ and an initial density of $10~\mathrm{cm^{-3}}$. Overplotted points indicate the simulation results, showing good agreement with the analytic estimates.
\label{fig:Metal-H2}
}
\end{figure}

Figure~\ref{fig:Metal-H2} summarizes the cooling regime of the post-shock gas on the $G_\mathrm{UV}$--$Z$ plane, showing the relative importance of metal-line and H$_2$ cooling.
The color scale indicates the relative importance of the two processes, with red corresponding to metal-line cooling dominance and blue to H$_2$ cooling dominance. The vertical axis represents the gas metallicity normalized to the solar value, $Z/Z_\odot$, while the horizontal axis shows the FUV intensity normalized to the Habing flux, $G_\mathrm{UV}/G_0$. The overplotted points correspond to the results of our simulations and demonstrate good agreement with the analytic estimates. In this fiducial case (colliding flows with a velocity of $20~\mathrm{km~s^{-1}}$ and an initial density of $10~\mathrm{cm^{-3}}$), metal-line cooling dominates over a wide range of parameter space, indicating that thermal instability is primarily driven by metal cooling.

\begin{figure}[!t]
\centerline{
\includegraphics[clip, width=0.45\textwidth]{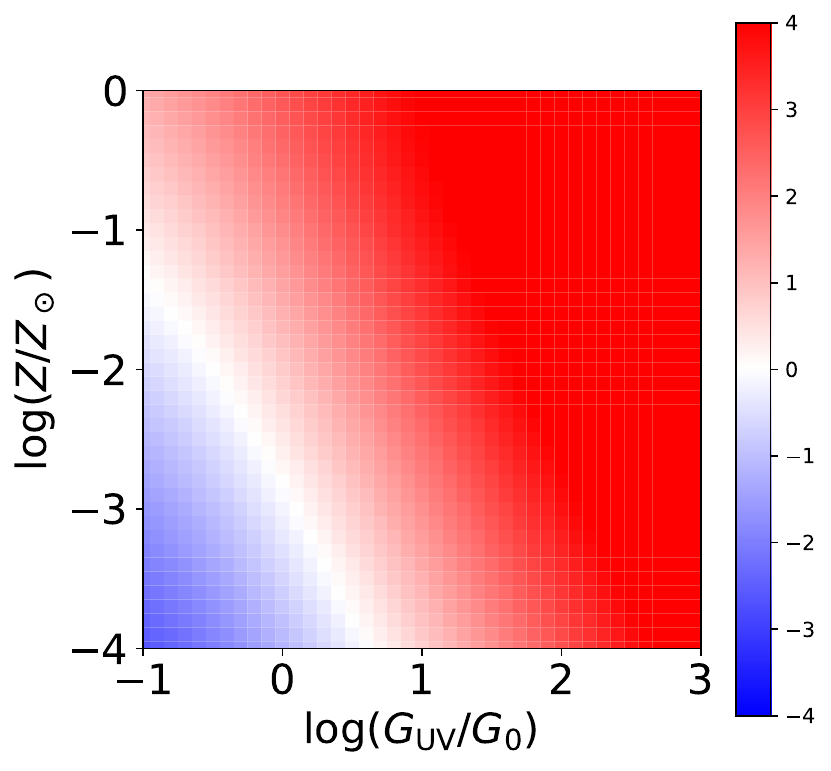}}
\caption{
Same as Figure~\ref{fig:Metal-H2}, but for colliding flows with a velocity of $40~\mathrm{km~s^{-1}}$ and an initial density of $1~\mathrm{cm^{-3}}$. Compared to the fiducial case, a region emerges in which H$_2$ cooling dominates over metal-line cooling, particularly at low metallicity and weak FUV intensity.
\label{fig:Metal-H2_v40}
}
\end{figure}

Figure~\ref{fig:Metal-H2_v40} shows the same quantity for a higher collision velocity of $40~\mathrm{km~s^{-1}}$ and a lower initial density of $1~\mathrm{cm^{-3}}$. Compared to the fiducial case, a distinct region emerges in which H$_2$ cooling dominates over metal-line cooling, particularly at low metallicity ($Z \lesssim 10^{-2} Z_\odot$) and weak FUV intensity. 
This demonstrates that the cooling regime is not uniquely determined by $Z$ and $G_\mathrm{UV}$, but also depends sensitively on the density and velocity of the colliding gas.

This shift arises because the lower density suppresses electron recombination, maintaining a higher free-electron abundance and enhancing H$_2$ formation through the H$^-$ channel. At the same time, metal-line cooling becomes less efficient at lower densities, making H$_2$ cooling relatively more important. Consequently, the dominant cooling process varies systematically across the parameter space, leading to different thermal evolutionary paths of the post-shock layer.
In regions where metal-line cooling dominates, efficient cooling drives strong compression and promotes the formation of dense clumps via thermal instability. In contrast, in regions where H$_2$ cooling dominates, the shape of the cooling function differs, which can modify or suppress the development of thermal instability \citep{Inoue2015}. Consequently, the formation of low-mass clumps and their subsequent growth through merging may be significantly altered.

Since efficient cooling is required for magnetic field amplification and the formation of dense structures, these differences directly translate into variations in the characteristic mass scale of star clusters. 
These results suggest that the interplay between radiative cooling processes and large-scale gas dynamics plays an important role in determining the environmental dependence of cluster formation. 

To determine which cooling process dominates, we estimate the physical conditions in the post-shock layer using the Rankine--Hugoniot jump conditions. 
The post-shock density and temperature set the cooling rates and chemical abundances, which in turn govern the subsequent thermal evolution. 

The metal-line cooling rate is evaluated using the cooling functions presented by \citet{wolfire2003neutral}. For H$_2$ cooling, we adopt the fitting formulae of \citet{glover2008} and \citet{glover2015}. The H$_2$ abundance is estimated assuming equilibrium between formation and photodissociation processes, including both dust-catalyzed formation and the H$^-$ channel. The destruction of H$_2$ is dominated by photodissociation by FUV radiation, making the H$_2$ fraction highly sensitive to the radiation field strength.

Based on the distributions shown in Figures~\ref{fig:Metal-H2} and \ref{fig:Metal-H2_v40}, the cooling behavior can be broadly classified into three regimes:

\noindent
(i) \textit{metal-line cooling-dominated regime}, where metal cooling efficiently drives thermal instability;

\noindent
(ii) \textit{H$_2$ cooling-dominated regime}, where molecular cooling becomes important at low metallicity in weak FUV environments;

\noindent
(iii) \textit{cooling-suppressed regime}, where strong FUV radiation inhibits H$_2$ formation and reduces the overall cooling efficiency.

In the metal-line cooling–dominated regime ($Z \gtrsim 10^{-2}~Z_\odot$), the cooling rate scales with metallicity, but the balance between heating and cooling remains similar, leading to a relatively weak dependence of the thermal state on $Z$. In this regime, efficient cooling enables strong compression and magnetic field amplification, resulting in the formation of dense, magnetically supported structures.

At lower metallicities ($Z \lesssim 10^{-2}~Z_\odot$), H$_2$ cooling can become important if the FUV radiation field is weak. In this case, molecular cooling allows the gas to reach high densities. 
Assuming a cosmic-ray ionization rate of $\zeta=3\times10^{-17}~{\rm s^{-1}}$ and optically thin photodissociation equilibrium, the H$_2$ abundance is estimated as $x_{\rm H_2}\sim1.1\times10^{-6} \left(G_{\rm UV}/G_0\right)^{-1}$ for $n=40~{\rm cm^{-3}}$ and $T=3000~{\rm K}$ \citep{Bialy2019}.
Using the H$_2$ cooling functions of \citet{glover2008} and \citet{glover2015}, this gives a cooling timescale of $t_{\rm cool,H_2}\sim18~{\rm Myr} \left(G_{\rm UV}/G_0\right)$. 
For example, when $G_{\rm UV}=0.1~G_0$, $t_{\rm cool,H_2}\sim1.8~{\rm Myr}$, which is shorter than the free-fall time of the shock-compressed layer.
This suggests that efficient H$_2$ cooling may facilitate gas compression and magnetic field amplification, potentially allowing the formation of dense, magnetically supported gas even when metal-line cooling is inefficient. 
However, because the shape of the H$_2$ cooling function differs from that of metal cooling, the development of thermal instability may be weakened or suppressed. As a result, fewer low-mass dense clumps may form, potentially altering their subsequent growth through merging and ultimately affecting the characteristic mass scale of star clusters.

In contrast, under strong FUV irradiation at low metallicity, photodissociation suppresses H$_2$ formation, and cooling becomes inefficient. In this cooling-suppressed regime, the gas remains at higher temperatures and lower densities, limiting compression and reducing the efficiency of magnetic field amplification. Consequently, gravitationally unstable structures are expected to form only at larger masses, leading to a higher characteristic mass scale of star clusters.

These results suggest that the interplay between radiative cooling processes and large-scale gas dynamics may play an important role in determining the environmental dependence of cluster formation. 
Future numerical simulations including self-gravity and stellar feedback over a wider range of metallicities, radiation field strengths, and collision parameters will be necessary to determine how different cooling regimes influence the formation of cluster-forming clumps and the resulting characteristic mass scale of star clusters.

\subsection{Implications for Star Cluster Formation in Observed High-Redshift Environments}
We now consider the applicability of our cluster-formation scenario to the compact star clusters recently identified by JWST. In the early Universe, gas inflows driven by cold accretion and galaxy interactions are expected to be much more common than in the local Universe, potentially creating high-pressure environments favorable for massive cluster formation. To assess this possibility, we estimate the characteristic ram pressures associated with these processes and examine the resulting implications for the formation of massive star clusters.

We first estimate the ram pressure associated with cold accretion. 
Cold accretion refers to filamentary gas inflow that penetrates deep into dark matter haloes without being shock-heated owing to efficient radiative cooling \citep{Dekel2006,Dekel2009}. 
Following \citet{Dekel2009}, the accretion rate onto a dark matter halo can be approximated as
\begin{equation}
\dot{M} \simeq 5.6~\ M_{\odot} \, \mathrm{yr^{-1}}~
\left(\frac{M_\mathrm{halo}}{10^{10} ~ M_{\odot}}\right)^{1.15}
\left(\frac{1+z}{10}\right)^{2.25}
f_{0.156},
\end{equation}
where $M_\mathrm{halo}$ is the halo mass, $z$ is the redshift, and $f_{0.156} \equiv f_{\rm b}/0.156$ is the baryon fraction normalized to the cosmic value of $f_{\rm b}=\Omega_{\rm b}/\Omega_{\rm m}=0.156$ \citep{Planck2020}.

Gas accretion is expected to occur at velocities comparable to the virial velocity of the host halo. The virial radius and virial velocity are given by \citet{Barkana2001} as
\begin{equation}
r_{\mathrm{vir}}
=
6.96~\mathrm{kpc}
\left(\frac{M_\mathrm{halo}}{10^{10}M_{\odot}}\right)^{1/3}
\left(\frac{1+z}{10}\right)^{-1},
\end{equation}
\begin{equation}
V_{\mathrm{vir}}
=
78.6~\mathrm{km\,s^{-1}}
\left(\frac{M_\mathrm{halo}}{10^{10}M_{\odot}}\right)^{1/3}
\left(\frac{1+z}{10}\right)^{1/2}.
\end{equation}
Here, we adopt a Planck-like cosmology with $h=0.6736$ \citep{Planck2020}. 
Assuming that the cold streams penetrate to the central disc with a characteristic radius $r_{\rm disc}=0.035\,r_{\rm vir}$ \citep{Krumholz2018}, the gas density in the streams can be estimated as
\begin{equation}
\begin{aligned}
n_{\mathrm{acc}}
&= f_\mathrm{cover}^{-1}\frac{\dot{M}}{4\pi r_{\rm disc}^2 V_{\rm vir}\,\mu m_{\rm H}}
= 2.1\times10^{2}~\mathrm{cm^{-3}} \\
&
\left(\frac{f_\mathrm{cover}}{0.03}\right)^{-1}
\left(\frac{M_\mathrm{halo}}{10^{10}~M_{\odot}}\right)^{0.15}
\left(\frac{1+z}{10}\right)^{3.75}
,
\end{aligned}
\label{eq:nacc}
\end{equation}
where $\mu$ is the mean molecular weight and $m_{\rm H}$ is the hydrogen mass. Here, $f_\mathrm{cover}$ denotes the covering factor of cold streams, which cosmological simulations suggest is of order a few percent within the virial radius \citep[e.g.,][]{Dekel2009,Faucher-Giguere2011}.

\begin{figure}[!t]
\centerline{
\includegraphics[clip, width=0.45\textwidth]
{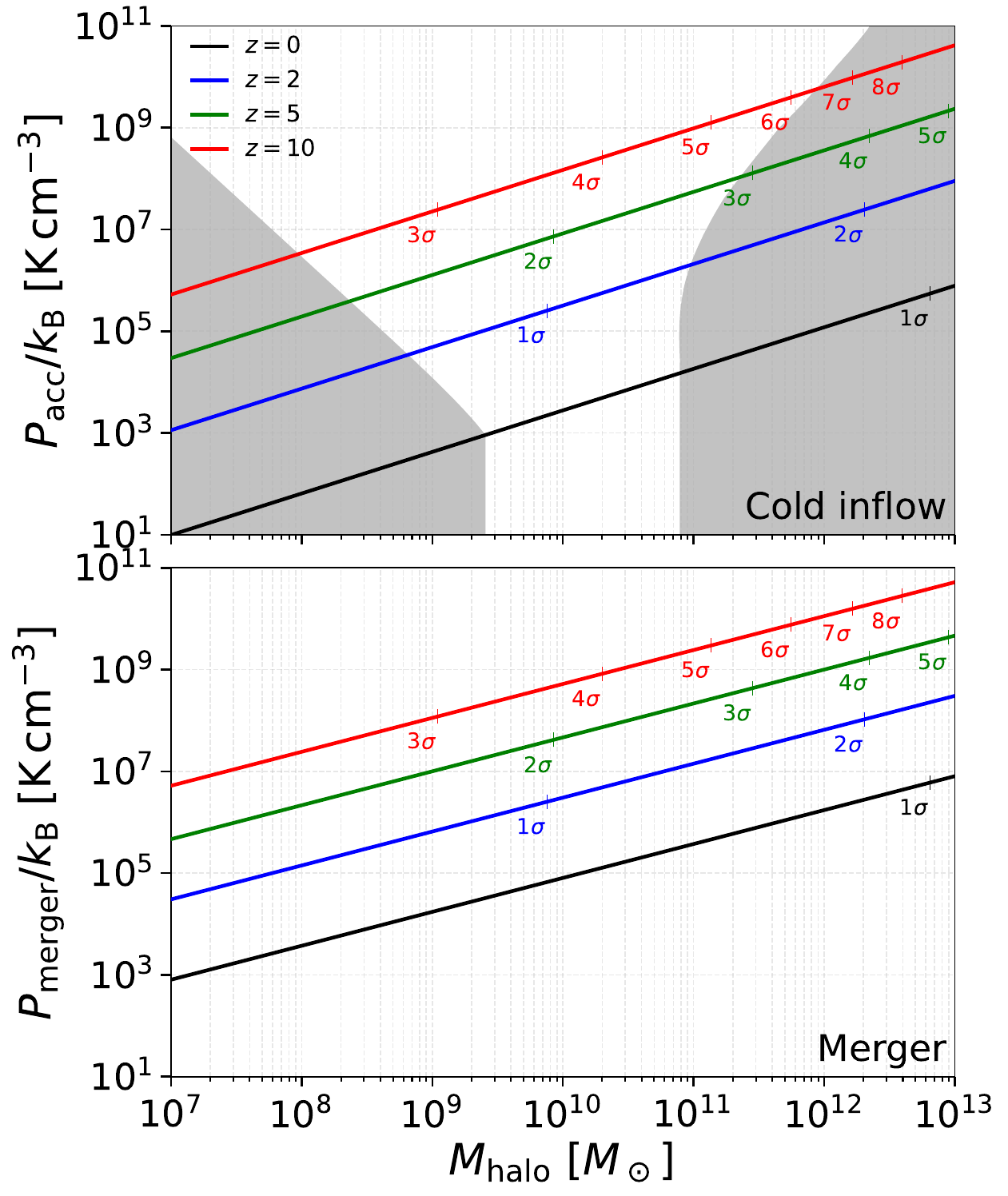}}
\caption{
Ram pressure expected from cold accretion (top panel) and galaxy--galaxy collisions (bottom panel), estimated using Equations~(\ref{eq:p-acc}) and (\ref{eq:p-col}), respectively. Different colors indicate different redshifts: black, blue, green, and red correspond to $z=0$, $2$, $5$, and $10$, respectively. 
The gray shaded region in the cold inflow panel indicates the halo mass range where cold inflow is not expected to occur. 
The labels along the curves indicate the corresponding fluctuation amplitudes ($\sigma$) of the host halos.
\label{fig:P-halo}
}
\end{figure}

The ram pressure associated with the accretion flow is then given by
\begin{equation}
\begin{aligned}
P_{\mathrm{acc}}/k_\mathrm{B}
&= \rho_\mathrm{acc} V_\mathrm{vir}^2/k_\mathrm{B}
= 9.4\times10^{7} ~\mathrm{K~cm^{-3}} \\
&
\left(\frac{f_\mathrm{cover}}{0.03}\right)^{-1}
\left(\frac{M_\mathrm{halo}}{10^{10} ~ M_{\odot}}\right)^{0.82}
\left(\frac{1+z}{10}\right)^{4.75}.
\end{aligned}
\label{eq:p-acc}
\end{equation}
The upper panel of Figure~\ref{fig:P-halo} shows the ram pressure expected from cold accretion as a function of halo mass at different redshifts, where the black, blue, green, and red curves correspond to $z=0$, $2$, $5$, and $10$, respectively.
Cold accretion is expected to operate only within a limited halo-mass range, bounded by the atomic-cooling threshold,
$M_{\rm min} \simeq 4 \times 10^{7}\, M_\odot
\left[(1+z)/10\right]^{-3/2}$
\citep{kiyuna2023,kiyuna2024},
and the critical halo mass above which stable virial shocks are expected to form,
$M_{\rm max}\sim10^{11}$--$10^{12}~M_\odot$,
following \citet{Birnboim2003}.
The gray shaded regions indicate halo masses for which cold accretion is not expected to occur. 
The labels along each curve indicate the significance of the corresponding density fluctuation ($1\sigma$, $2\sigma$, $3\sigma$, and higher), estimated the \texttt{Colossus} cosmology package \citep{diemer2018}.
The ram pressure increases steeply with redshift,
$P_{\rm acc}\propto(1+z)^{4.75}$,
reaching values of $\sim10^{7}$--$10^{10}\,\mathrm{K\,cm^{-3}}$ in massive haloes at $z\gtrsim5$. Such pressures are substantially higher than those typically found in local galaxies and fall within the range required for the formation of massive star clusters according to our analytic model.

Galaxy--galaxy collisions are another promising mechanism for the formation of massive star clusters. To estimate the characteristic gas density in colliding galaxies, we adopt the disc model of \citet{Faucher-Giguere2013}, which assumes a marginally stable disc with Toomre $Q \sim 1$. In this framework, the mean gas density is given by
\begin{equation}
\begin{aligned}
\bar{n}_{\mathrm{merger}} 
&= \frac{v_\mathrm{c}^{2}}{\sqrt{2}\pi G r^{2} m_{\mathrm{p}}} \\
&\approx 0.85~\mathrm{cm}^{-3}
\left(\frac{v_\mathrm{c}}{200~\mathrm{km\,s^{-1}}}\right)^{2}
\left(\frac{r}{10~\mathrm{kpc}}\right)^{-2},
\end{aligned}
\end{equation}
where $v_\mathrm{c}$ is the circular velocity and $r$ is the characteristic disc radius.
This expression corresponds to the gas self-gravity limit of the vertical dynamical equilibrium model of \citet{Ostriker2010,Kim2011}, in which the vertical gravity is dominated by the gas self-gravity.
Following \citet{Krumholz2018}, we adopt
$r = r_{\mathrm{disc}} = 0.035\,r_{\mathrm{vir}}$
and
$v_\mathrm{c}\simeq 1.7\,V_{\mathrm{vir}}$.
Substituting these relations yields
\begin{equation}
\bar{n}_{\mathrm{merger}}
\approx 6.4\times 10^2~\mathrm{cm}^{-3}
\left(\frac{1+z}{10}\right)^{3}.
\label{eq:nmar}
\end{equation}

For galaxy collisions, we assume a characteristic collision velocity comparable to the virial velocity of the host halo. The resulting ram pressure is
\begin{equation}
\begin{aligned}
P_{\mathrm{merger}}/k_\mathrm{B}
&= \rho_\mathrm{merger} V_\mathrm{vir}^2 \sin^2 {\left( \theta_\mathrm{merger} \right)} /k_\mathrm{B} \\
&
= 2.4\times10^{8} ~\mathrm{K~cm^{-3}}\left(\frac{M_\mathrm{halo}}{10^{10} ~M_{\odot}}\right)^{2/3}
\left(\frac{1+z}{10}\right)^{4}.
\end{aligned}
\label{eq:p-col}
\end{equation}
Here, we adopt $\theta_\mathrm{merger}=60^\circ$ as a representative value. 

The lower panel of Figure~\ref{fig:P-halo} shows the corresponding ram pressure as a function of halo mass and redshift. Owing to the strong redshift dependence of the gas density, the ram pressure reaches $\sim10^{8}$--$10^{11}~\mathrm{K~cm^{-3}}$ in massive galaxies at $z\gtrsim5$. 
We note that this estimate assumes collisions between uniform gaseous discs with a fixed collision angle ($\theta_{\rm merger}=60^\circ$) and does not account for the multiphase and inhomogeneous structure of the interstellar medium. 
In particular, for collisions between molecular clouds, such as those in the Antennae galaxies \citep{tsuge2021formation2}, the ram pressure should be estimated using the densities of the colliding clouds rather than the mean gas density of the galactic disc.
Therefore, in such cases, the enhanced ram pressure can be estimated by multiplying the value given by Equation~(\ref{eq:p-col}) by the density contrast between the colliding clouds and the mean disc gas. 

\begin{figure}[!t]
\centerline{
\includegraphics[clip, width=0.45\textwidth]
{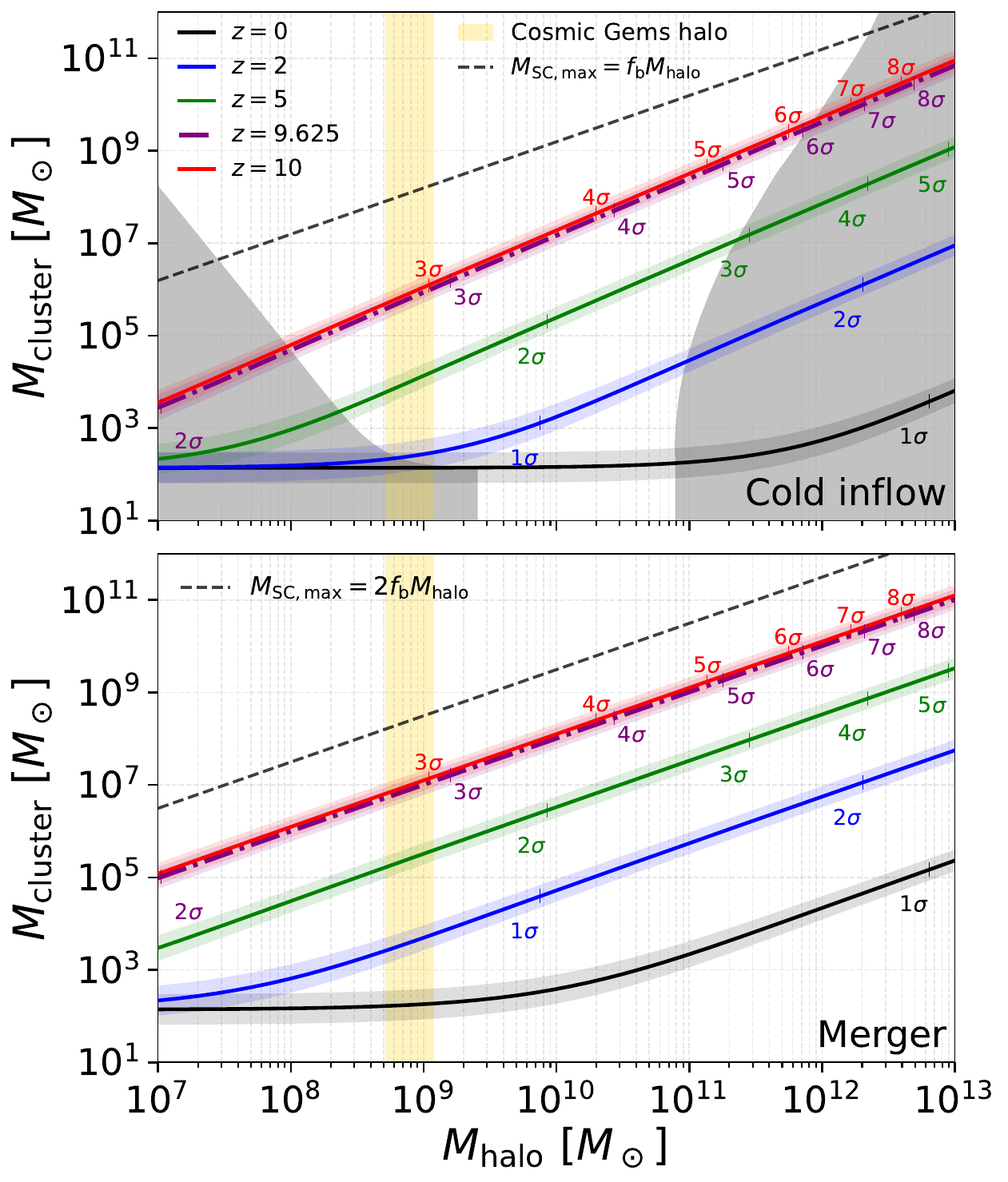}}
\caption{
Figure~\ref{fig:P-halo} converted into cluster mass using Equation~(\ref{eq:Msc}). The color coding is the same as in Figure~\ref{fig:P-halo}: black, blue, green, and red correspond to $z=0$, $2$, $5$, and $10$, respectively. The gray shaded region in the cold inflow panel indicates the halo mass range where cold inflow is not expected to occur. The black dashed lines indicate the maximum available baryonic mass within the halo, $M_{\rm b,max}=f_{\rm b}M_{\rm halo}$ for the cold inflow case and $M_{\rm b,max}=2f_{\rm b}M_{\rm halo}$ for the merger case.
\label{fig:Msc-Mhalo}
}
\end{figure}

Figure~\ref{fig:Msc-Mhalo} shows the predicted cluster mass as a function of halo mass, obtained by applying Equation~(\ref{eq:Msc}) to the ram pressures shown in Figure~\ref{fig:P-halo}.
The Cosmic Gems arc is shown as an illustrative example by the yellow shaded region. 
This system, observed at $z\simeq9.625$, has an estimated total stellar mass of $M_\star \simeq 2.4$--$5.6\times10^7~M_\odot$ \citep{adamo2024,Bradley2024}. Recent studies have suggested that some galaxies at $z\gtrsim10$ may achieve baryon-to-star conversion efficiencies of $\epsilon_\star \gtrsim 0.1$--$0.3$ \citep{inayoshi2022lower}. Adopting a fiducial value of $\epsilon_\star=0.3$, the observed stellar mass corresponds to a halo mass of $M_{\rm halo}\simeq0.5$--$1.2\times10^9~M_\odot$, as indicated by the yellow shaded region in Figure~\ref{fig:Msc-Mhalo}.
Substituting this halo-mass range into Equations~(\ref{eq:p-acc}) and (\ref{eq:p-col}) yields ram pressures of $P_{\rm acc}/k_{\rm B}\simeq1.1$--$2.2\times10^{7}~\mathrm{K~cm^{-3}}$ and $P_{\rm merger}/k_{\rm B}\simeq0.63$--$1.1\times10^{8}~\mathrm{K~cm^{-3}}$, respectively. 
These pressures correspond to characteristic cluster masses of $\sim10^{5}$--$10^{7}~M_\odot$, consistent with the range inferred for the Cosmic Gems system \citep{adamo2024}. 
The corresponding cloud radii are estimated to be $R_{\rm cl}\simeq13$--$58~{\rm pc}$.
Although these radii are substantially larger than the observed sizes of bound clusters, the simulations of \citet{fukushima2020star,fukushima2024impacts} show that the gravitational collapse of such clouds typically produces bound clusters with $R_{\rm bound}\sim0.1R_{\rm cl}$.
This implies $R_{\rm bound}\simeq1.3$--$5.8~{\rm pc}$, comparable to the observed sizes of YMCs.

The above estimates assume efficient cooling and magnetic field amplification in the shock-compressed gas.
As discussed in Section 4.1, the applicability of this assumption depends primarily on metallicity, although efficient H$_2$ cooling may allow our model to remain applicable even at very low metallicities under weak FUV radiation fields (see Section 4.2).
Observationally, \citet{Umeda2026arXiv} investigated the mass--metallicity relation of galaxies at $z\simeq4.5$--9.8 using JWST observations, extending the relation down to $M_\star\sim10^{6.6}~M_\odot$.
Applying their mass--metallicity relation at this lower stellar-mass limit gives an estimated metallicity of $Z\sim0.04~Z_\odot$, using the oxygen abundance as a proxy for metallicity. 
Adopting the same baryon fraction $f_b=0.156$ and baryon-to-star conversion efficiency $\epsilon_\star=0.3$ as used for Cosmic Gems, this stellar mass would correspond to a halo mass of $M_{\rm halo}\sim8.5\times10^7~M_\odot$. 
This metallicity is well above the approximate lower limit estimated under the representative physical conditions in Section 4.1, suggesting that efficient metal-line cooling may remain important and that our analytical model may still be applicable to such low-mass galaxies. 
However, it remains difficult to determine the minimum halo mass down to which the analytical predictions shown in Figure~\ref{fig:Msc-Mhalo} remain applicable. 
In particular, it remains uncertain whether the mass--metallicity relation of \citet{Umeda2026arXiv} can be extrapolated to galaxies with stellar masses below $M_\star\sim10^{6.6}~M_\odot$, where observational constraints are still limited.
Furthermore, the mass--metallicity relation exhibits intrinsic scatter, and the metallicities of individual galaxies depend on their star formation and chemical enrichment histories.
The conversion from stellar mass to halo mass also depends on the assumed stellar mass fraction, which is particularly uncertain for low-mass galaxies.
Future observations of lower-mass galaxies, together with further investigations of their chemical enrichment and gas cooling processes, will be necessary to clarify the range of halo masses over which our analytical model is applicable. 

\vspace{0.5cm}

\section{Summary}
We have investigated the formation of massive star-cluster progenitors triggered by fast H{\sc I} gas collisions in low-metallicity and UV-irradiated environments. Using three-dimensional MHD simulations including self-gravity, non-equilibrium chemistry, radiative cooling and heating, and photoionization feedback from massive stars, we examined how metallicity and the ambient FUV radiation field affect the evolution of the post-shock layer and the resulting mass scale of dense clumps. Our main results are summarized as follows.

\begin{itemize}

\item In all models explored in this study, the colliding flows produce a compressed post-shock layer in which radiative cooling induces thermal instability. Small dense clumps formed by this instability subsequently grow through gravitational accretion and merging, eventually becoming massive cluster-forming clumps. This evolutionary sequence is largely unchanged over the explored range of metallicities and FUV radiation field strengths, as long as the post-shock gas cools efficiently before significant gravitational contraction of the layer occurs.

\item The internal support of dense clumps is dominated by magnetic pressure rather than turbulent or thermal pressure. Radiative cooling promotes compression of the post-shock gas, amplifying the magnetic field through flux freezing until the magnetic pressure becomes comparable to the upstream ram pressure. As a result, the stability of dense clumps is controlled primarily by the dynamical conditions of the collision. In the fiducial model, low-mass clumps are stabilized by magnetic and thermal support, whereas more massive clumps become gravitationally unstable and can proceed toward star formation.

\item We construct a simple analytic model for the critical mass above which clumps become gravitationally unstable. In this model, the amplified post-shock magnetic pressure is set by the upstream ram pressure, while the thermal contribution is determined by the equilibrium temperature of the dense gas. The predicted critical clump masses agree broadly with our simulations, our previous high-velocity collision models, and observed YMC-forming regions. This agreement suggests that magnetic-pressure-regulated fragmentation provides a useful framework for understanding the ram-pressure dependence of massive star cluster formation.

\item Within the parameter range directly simulated here, metallicity has only a weak effect on the characteristic clump mass, whereas the FUV radiation field produces a modest secondary effect by raising the equilibrium temperature and hence the thermal support. This weak metallicity dependence arises because the dominant heating and cooling processes both scale approximately with metallicity when a fixed dust-to-metal ratio is assumed. However, the thermal state may become more sensitive to metallicity if the dust-to-metal ratio varies in low-metallicity environments.

\item Our cooling-regime analysis suggests that the nature of post-shock fragmentation may change outside the fiducial parameter range. In metal-line-cooling-dominated regimes, efficient cooling drives strong compression and magnetic field amplification. At lower metallicities and weak FUV fields, H$_2$ cooling can become important, while strong FUV irradiation can suppress H$_2$ formation and reduce the overall cooling efficiency. These regimes may alter the formation of low-mass clumps and therefore the subsequent growth of cluster-forming clouds.

\item We discuss the implications of our results for massive star cluster formation in high-redshift galaxies. Simple estimates indicate that cold accretion and galaxy--galaxy collisions in the early Universe can generate ram pressures much higher than those typical of nearby galaxies. Such high-pressure environments are therefore favorable for producing massive, magnetically supported clumps that can form stellar clusters with masses comparable to those of compact star clusters recently identified by JWST. Future simulations covering a wider range of collision velocities, densities, magnetic-field geometries, dust-to-metal ratios, and feedback processes will be required to test this scenario more quantitatively.

\end{itemize}

\begin{acknowledgments}
We thank K. Tsuge, K. Tomida, K. Kimura, and M. Kiyuna for helpful comments and suggestions. 
Numerical computations were carried out on the Cray XD2000 system at the Center for Computational Astrophysics, National Astronomical Observatory of Japan. 
The computations were also performed under the JHPCN Joint Research Projects using the supercomputer Flow at the Information Technology Center, Nagoya University. 
Numerical computations were also carried out on the Yukawa-21 supercomputer system at the Yukawa Institute for Theoretical Physics, Kyoto University. 
This work was supported by Grants-in-Aid for Scientific Research from the Ministry of Education, Culture, Sports, Science and Technology (MEXT) of Japan under Grant Nos. 26K17188 (RM), 22H00149 and 26H02060 (KO), and 23H00129 and 26H02068 (TI).
This work was supported by the international research ecosystem “NEXUS Research Fellowship Program”.
This work was also supported by the Japan Foundation for Promotion of Astronomy. 
The work of W-T.K.\ was
supported by the grant of the National Research Foundation of Korea (RS-2025-00517264).
ChatGPT (OpenAI; GPT-5.6, GPT-6, and GPT-6.2) was used to assist with literature searches, refinement of data analysis scripts, visualization, language editing, and translation. All AI-assisted outputs were carefully reviewed and verified by the authors, who take full responsibility for the final content of the manuscript.

\end{acknowledgments}

\bibliography{sample701}{}
\bibliographystyle{aasjournalv7}

\end{document}